\documentclass[prl,aps,amssymb,twocolumn,superscriptaddress,notitlepage]{revtex4-2}
\usepackage{amsmath}
\usepackage{amssymb}
\usepackage{amsthm}
\usepackage{amsfonts}
\usepackage{listings}
\usepackage{physics}
\usepackage{enumerate}
\usepackage{latexsym}
\usepackage{psfrag}
\usepackage{bm}
\usepackage{graphicx}
\usepackage{float}
\usepackage[caption=false]{subfig}
\usepackage{blkarray}
\usepackage{array}
\usepackage{color}
\usepackage[normalem]{ulem}
\usepackage{comment}
\usepackage{hyperref}
\hypersetup{
     colorlinks = true,
     linkcolor = magenta,
     citecolor = magenta
}

\renewcommand{\paragraph}[1]{\par\textit{#1}---\ignorespaces}

\def\beq{\begin{equation}}
\def\eeq{\end{equation}}
\def\bal{\begin{aligned}}
\def\eal{\end{aligned}}

\theoremstyle{definition}

\theoremstyle{plain}

\begin{document}

\title{Momentum-Dependent Quantum Fisher Information as a Fidelity Bound}

\author{David Ba{\l}ut}
\email{db2052@cam.ac.uk}
\affiliation{TCM Group, Cavendish Laboratory, University of Cambridge, Cambridge CB3 0HE, United Kingdom}

\author{Barry Bradlyn}
\email{bbradlyn@illinois.edu}
\affiliation{Department of Physics, University of Illinois Urbana-Champaign, Urbana, Illinois 61801, USA}
\affiliation{Anthony J.~Leggett Institute for Condensed Matter Theory, University of Illinois Urbana-Champaign, Urbana, Illinois 61801, USA}

\date{\today}

\begin{abstract}
    Quantum entanglement and complexity are thought to underpin many exotic fermionic many-body systems.
    Recent efforts to study entanglement in condensed matter systems have focused on the quantum Fisher information (QFI) as a witness of multipartite entanglement due to its ease of experimental measurement.
    However, the QFI gives only a discrete witness of $k$-site entanglement rather than a continuous metric of entanglement.
    Additionally for fermionic systems, even simple ground states (such as band insulators) are formally highly entangled due to competition between kinetic and potential energy, making the QFI a weak witness  of entanglement.
    In this work, we show that the momentum dependence of the QFI of local observables can be used to overcome these limitations.
    We show that averaging the QFI over $\mathbf{q}$ places a precise fidelity bound on how well a given state can be best approximated by a $k$-site entangled state.
    We apply our bound to the Su-Schrieffer-Heeger chain and the 1D Hubbard model.
    We find in both cases that the QFI certifies entanglement only at nonzero $\mathbf{q}$, and that our bound on the fidelity gives nontrivial constraints on state approximation.
    Our results provide a theoretical foundation for future experimental studies of entanglement in fermionic systems, as well as motivating theoretical pursuits in the connection between quantum state geometry and entanglement. 
\end{abstract}
\maketitle

\paragraph{Introduction}
Entanglement in quantum many-body systems is the source of a wide variety of exotic and interesting phenomena from topological phases of matter to high-temperature superconductivity, strange metallicity, and Mott insulation~\cite{amico2008entanglement}. 
Measuring, harnessing, and tuning entanglement between particles in many-body systems are important steps toward designing new quantum phases and devices~\cite{horodecki2009quantum}.
Unfortunately, despite its central role in determining the strangeness of the quantum world, entanglement is notoriously hard to measure in many-body systems as it is essentially nonlocal~\cite{kitaev2006topological,li2008entanglement,wolf2008area,zaletel2015constraints}. 
Unlike in simple systems of qubits or cold atomic gases, the experimental tools of condensed matter physics are not suited to studying particles or subsystems in isolation. 
Furthermore, the large number of constituent particles in even mesoscopic solid-state devices can lead to rapid decoherence of most direct local signatures of entanglement. 

To circumvent these issues, attention has recently turned toward indirect (but measurable) witnesses of entanglement. 
One such witness is the quantum Fisher information (QFI). 
The QFI gives a quantitative measure of the distinguishability between infinitesimally close quantum states. 
In particular, given two density matrices $\rho$ and $\rho'=\rho+d\rho$, we can quantify their similarity using the fidelity~\cite{BengtssonZyczkowski2006}
\begin{equation}
    \mathcal{F}(\rho,\rho') = \left(\text{Tr}\sqrt{\sqrt{\rho}\,\rho'\sqrt{\rho}}\right)^2.
\end{equation}
The fidelity is a natural distance metric on the space of quantum states (strictly speaking, it is the squared cosine of the Bures angular distance), arising as the extremum of the overlap between all possible purifications of $\rho$ and $\rho'$.
The QFI appears as the leading-order contribution to $1-\mathcal{F
}$ expanded to second order in the infinitesimal $d\rho$. 
It therefore measures the distance between nearby quantum states, and for pure states reduces to the well-known Fubini-Study quantum metric~\cite{HUBNER1992239,guan2026} that has attracted attention due to its role in governing quantum geometric effects~\cite{Onishi2025,souza2000polarization,souza2025optical,verma2026quantum,yu2025quantum}. 
Through the quantum Cram\'er-Rao bound, the QFI gives a fundamental limit to our ability to estimate properties of a quantum state from a finite number of measurements~\cite{braunstein1994statistical}.

Importantly, the QFI is directly accessible using spectroscopic techniques. 
In groundbreaking work, Ref.~\cite{Hauke2016} showed that the QFI associated with a deformation generated by a Hermitian operator $\mathcal{O}$ can be written as an integral over frequency of the dynamical susceptibility of $\mathcal{O}$.  
Concretely, given the thermal equilibrium state $\rho$ and perturbed state $\rho_{d \theta} = e^{-i d\theta \mathcal{O}} \rho e^{i d\theta \mathcal{O}}$, the QFI of these two states is defined as $F_Q[\rho, \mathcal{O}] =2 \sum_{n,m} \frac{(p_n -p_m)^2}{p_n + p_m} |\mathcal{O}_{nm}|^2$ where $|n\rangle,|m\rangle$ are many-body eigenstates, $p_n$ are the associated Boltzmann weights, and $\mathcal{O}_{nm} = \langle n| \mathcal{O}| m\rangle$.
Reference~\cite{Hauke2016} showed that 
\begin{equation}
    \frac{F_Q[\rho,\mathcal{O}]}{N} = \frac{4}{\pi} \int_0^\infty d\omega \tanh(\omega/2T) \chi''(\omega,T),
    \label{eq: hauke QFI sum rule}
\end{equation}
where $N$ is the number of sites in the system and $\chi''(\omega,T) = \frac{\pi}{N} \sum_{n,m} (p_n - p_m) |\mathcal{O}_{nm}|^2 \delta(\omega + E_n - E_m)$ is the dynamical susceptibility of $\mathcal{O}$ obtained from (the imaginary part of) the Kubo formula~\footnote{Note that, for later convenience, we normalize the response function by the number of sites in the system rather than the system volume.}.

The role of the QFI as an entanglement witness was first highlighted in Refs.~\cite{Hyllus2012,toth2012multipartite}, where it was shown that for systems with local Hilbert spaces, the Fisher information places a lower bound on the degree of multipartite entanglement. 
Later, Ref.~\cite{CostaDeAlmeida2021} extended this bound to fermionic states by introducing the notion of fermion $k$-producibility. 
In particular, consider a $d$-dimensional lattice theory of fermions on $N$ sites, where the number of fermions is conserved. 
Consider dividing the system into disjoint blocks $\mathbf{b}$, each consisting of $|\mathbf{b}|$ sites. 
Blocks need not be connected subsets of the lattice. 
A $k$-producible state $\ket{\Psi}$ is one that can be decomposed as $|\Psi \rangle = \prod_{\mathbf{b}} C_{\mathbf{b}} |0 \rangle$ where $|\mathbf{b}| \le k$ and $C_{\mathbf{b}}$ is an operator made up of linear combinations and products of fermion operators with support only within block $\mathbf{b}$. 
If a state is $(k+1)$-producible but not $k$-producible, we will call it $(k+1)$-site entangled~\cite{generalModeEntanglement}. 
Reference~\cite{CostaDeAlmeida2021} showed that, for a local observable $\mathcal{O}$ with bounded spectrum of width $\Delta$ per site, if the QFI associated with $\mathcal{O}$ satisfies $F_Q > N k \Delta^2$ then the state must be at least $(k+1)$-site entangled~\cite{supp}. 
Owing to its  measurability, the QFI has been studied to determine entanglement and quantum geometry in band insulators~\cite{Balut2025,Balut2026}, Fermi-liquid and non-Fermi-liquid metals~\cite{Wang2025,Mazza2026,fang2025amplified,baykusheva2023witnessing,balut2025quantum,ding2026transport}, and strongly correlated magnets~\cite{tenhuisen2026observation,fang2026quantum,liu2025entanglement}.

Note that for fermions, strict $k$-producibility is a limited measure of entanglement. 
First, all fermionic states have a degree of ``trivial'' intrinsic entanglement arising from the Pauli principle, since antisymmetry of the wave function means that fermionic wave functions rarely factorize into purely isolated blocks. 
As such, even free fermion systems may be formally $k=\infty$ producible. 
For example, consider a tight-binding model of a band insulator. 
The ground state of such a system can be described in terms of the filling of localized Wannier functions. 
In the position basis, such a system can only be $k$-producible for a finite $k$ if the Wannier functions all only have support on a finite number of sites. 
This only happens for fine-tuned special cases, as generically Wannier functions have exponential tails (or even power-law tails in the case of topological insulators). 
Thus, the utility of the QFI as an entanglement witness for fermions remains an open question.

In this Letter, we remedy this issue by studying the distribution of the QFI in momentum space. 
We show that the QFI as a function of wavevector can place fundamental constraints on how well a system can be approximated (via the fidelity) by a $k$-producible fermionic state. 
In particular, our result brings to light how the momentum-resolved QFI reveals entanglement at different length scales in a quantum material.
Our bound Eq.~\eqref{eq: infidelity bound (main result)} is similar in spirit to the results of Refs.~\cite{cramer2011measuring,marty2014quantifying}, which considered a similar approach to separable, rather than $k$-producible, states. It also extends the logic of Ref.~\cite{augusiak2016asymptotic}, which considered a similar bound for qubit systems at finite size.

The structure of this Letter is as follows. 
First, we define the QFI as a function of wavevector and show it indeed witnesses fermionic multipartite entanglement. 
Next, we show that the nonzero wavevector QFI gives a lower bound on the ``infidelity'' between the ground state and a $k$-producible one. 
Finally, we apply our results to the Su-Schrieffer-Heeger (SSH) model and the one-dimensional (1D) Hubbard model to investigate how multipartite entanglement can be quantified by our bound. 

\paragraph{Quantum Fisher information as a function of wavevector}
While the QFI has been typically studied in the $\mathbf{q}\to 0$ limit, we illustrate how the QFI in momentum space is a valid entanglement witness at any $\mathbf{q}$.
In particular, we will show that we can use $\mathbf{q}$ as a parameter to optimize the tightness of entanglement witness bounds for the QFI. 
We will focus on the local number density $n_\mathbf{q}$ for its relevance to experiments~\cite{Balut2025,Balut2026} and to show that even though $n_\mathbf{q}$ is not Hermitian, its QFI is well defined. 
In the Supplemental Material (SM) we show that our main results hold for any local (supported on a single site), Hermitian, fermion-parity-even observable~\cite{supp}. 

First, the fermion density at finite wavevector is defined as 
\begin{equation}
    n_\mathbf{q} = \sum_{\mathbf{r}} e^{-i \mathbf{q} \cdot \mathbf{r}} n_{\mathbf{r}},
\end{equation}
where $n_{\mathbf{r}} = \sum_\alpha c^\dagger_{\mathbf{r},\alpha}c_{\mathbf{r},\alpha}$ and $c_{\mathbf{r},\alpha}$ is the annihilation operator at site $\mathbf{r}$ with orbital and spin indexed by $\alpha$. 
We can define the momentum-dependent, intensive QFI $f_Q(\mathbf{q})$ associated with $n_\mathbf{q}$ using the sum rule of Eq.~\eqref{eq: hauke QFI sum rule},
\begin{equation}
f_Q(\mathbf{q}) = \frac{4}{\pi}\int_0^\infty d\omega\, \tanh\frac{\omega}{2T}\chi''(\mathbf{q},\omega,T),
\end{equation}
where $\chi''(\mathbf{q},\omega,T)$ is the \emph{intensive} susceptibility.
Even though $n_\mathbf{q}=n^\dag_{-\mathbf{q}}$ is not Hermitian, we can decompose it into Hermitian components
\begin{equation}
    n_{\mathbf{q}} = \mathcal{O}_c(\mathbf{q}) - i\,\mathcal{O}_s(\mathbf{q}),
\end{equation}
where $ \mathcal{O}_c (\mathbf{q}) = \sum_{\mathbf{r}} \cos(\mathbf{q}\cdot\mathbf{r})\, n_{\mathbf{r}}$ and $\mathcal{O}_s (\mathbf{q}) = \sum_{\mathbf{r}} \sin(\mathbf{q}\cdot\mathbf{r})\, n_{\mathbf{r}}$ are sums of local Hermitian operators. 
It follows then from the definition Eq.~\eqref{eq: hauke QFI sum rule} of the QFI that~\cite{supp}
\begin{equation}
    f_Q(\mathbf{q}) = \frac{1}{N}\left(F_Q[\mathcal{O}_c(\mathbf{q})] + F_Q[\mathcal{O}_s(\mathbf{q})]\right),
\end{equation} 
where the non-Hermitian cross terms vanish by antisymmetry when computing the double sum over eigenstates in the susceptibility. 

We note further that by the triangle inequality $f_Q(\mathbf{q})$ witnesses entanglement just like $F_Q[\rho,\mathcal{O}]$.  
That is, if 
\begin{equation}\label{eq:single_witness}
f_Q(\mathbf{q}) > k \Delta^2,
\end{equation} 
where $\Delta$ is the spectral width of each $n_\mathbf{r}$~\footnote{Note that for systems where different sites have different numbers of orbitals, $\Delta$ is the largest spectral width of all the $n_\mathbf{r}$.},  the state must be at least $(k+1)$-site entangled~\cite{supp}. 
In this sense, momentum can be thought of as a tuning parameter for the QFI as an entanglement witness.
That is, $f_Q^\mathrm{max}=\sup_{\mathbf{q}} f_Q(\mathbf{q})$ can be chosen to find the tightest entanglement witness over all $f_Q(\mathbf{q})$.

\paragraph{Bounding the infidelity}
While the role of the QFI as an entanglement witness is useful and experimentally accessible, one main limitation comes from the lack of tightness of even the optimal bound. 
Simple band insulators can be $k\to \infty$ producible states due to exponential tails in their Wannier functions.
Intuitively, however, we would expect that small exponential tails like this should not qualitatively affect how similar a wave function is to a $k$-producible one in the thermodynamic limit.
This motivates us to ask whether the QFI at finite wavevector reveals how well a given state can be approximated by a finite $k$-producible one. 
To do so, let us introduce the $k$-fidelity $F_{k}$ between the true ground state $\rho$ and a $k$-producible state $\rho_{k}$ defined as $F_{k} \equiv \mathcal{F}(\rho,\rho_{k})$.
We can choose $\rho_k$ such that $F_k$ is as large as possible.
In this sense, $\rho_k$ is the best $k$-producible approximation to $\rho$. 
By averaging the QFI over a set of wavevectors $\mathcal{K}$ we will find that the QFI gives a lower bound on the \emph{infidelity} $(1-F_{k})$~\cite{wei2003geometric,streltsov2010linking} even in the thermodynamic limit. 

To see this, we can consider the set of wavevectors $\mathcal{K}$ such that $f_Q(\mathbf{q} \in \mathcal{K}) \ge k\Delta^2$. 
We define the average of the QFI over $\mathcal{K}$, denoted by $\overline{f_Q}(\mathcal{K}) \equiv \frac{1}{|\mathcal{K}|}\sum_{\mathbf{q}\in\mathcal{K}} f_Q(\mathbf{q})$.
Our main result is that the infidelity $1-F_k$ is bounded from below by
\begin{align}
1-F_{k} &\ge \frac{|\mathcal{K}|}{4N}\left(\frac{\sqrt{\overline{f_Q}(\mathcal{K})}}{\Delta}-\sqrt{k}\right)^{2},
\label{eq: infidelity bound (main result)}
\end{align}
where $|\mathcal{K}|$ is the number of wavevectors in $\mathcal{K}$.
In particular, as long as the fraction $|\mathcal{K}|/N$ is chosen to be nonzero in the $N\rightarrow\infty$ limit, this bound can be nontrivial even for large system sizes. 
(For instance, transmission inelastic electron scattering may be a suitable probe for which the QFI can be measured across the Brillouin zone~\cite{teelsPRB}.) 

We give a detailed derivation of Eq.~\eqref{eq: infidelity bound (main result)} in the SM~\cite{supp}.
It follows from three main facts.
First, we can rewrite the fidelity $F_k$ as an overlap between purifications of $\rho$ and $\rho_k$.
In terms of the purifications, the QFI appears in the expansion of the wave function overlap on the purified Hilbert space.
We then use our local observable to construct an operator $G$ on the purified Hilbert space whose variance in the purified state upper bounds the QFI.
Finally, we show how the variance of $G$ is upper bounded by a function of $F_k$ due to the fact that the fidelity is defined by extremizing over purifications.

Examining Eq.~\eqref{eq: infidelity bound (main result)}, we see that the QFI averaged over a subset of momenta gives a lower bound on $1-F_k$ that is nonvacuous whenever we can choose $\overline{f_Q}(\mathcal{K})/\Delta^2> k$, which is the single-$\mathbf{q}$ inequality for the QFI as an entanglement witness in Eq.~\eqref{eq:single_witness}.
Our result turns this logical test of multipartite entanglement into a quantitative bound on our ability to approximate a multipartite entangled state of fermions.
Note also that leveraging the momentum dependence is essential to Eq.~\eqref{eq: infidelity bound (main result)}~\cite{marty2014quantifying}.
If we instead tried to use the single-$\mathbf{q}$ formula to derive a bound, the prefactor on the right-hand side would decay as $1/N$ in the thermodynamic limit.
By exploiting the information contained in $f_Q(\mathbf{q})$ at different length scales (wavevectors), however, we get a quantitative bound that survives even as $N\rightarrow\infty$. 

As a proof of principle, we now investigate what Eq.~\eqref{eq: infidelity bound (main result)} can tell us about bounds on $1-F_k$ in two examples. 

\begin{figure*}[t]
    \centering
    \includegraphics[width=\textwidth]{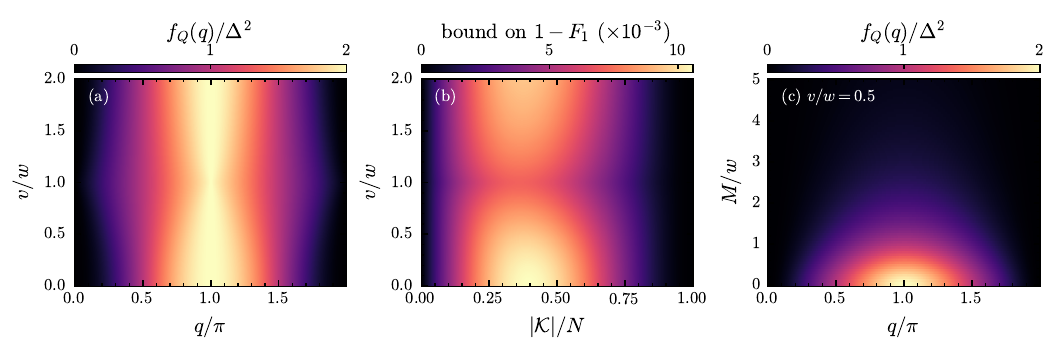}
    \caption{(a),(b) SSH model with $M=0$; (a) $f_Q(\mathbf{q})$ as a function of intracell hopping and momentum $\mathbf{q} \equiv q$. 
    Two-site entanglement is certified for $q\in [\pi/2, 3\pi/2]$.
    (b) Lower bound of Eq.~\eqref{eq: infidelity bound (main result)} on the $k=1$ producible infidelity.
    $\mathcal{K}$ is a symmetric window of momenta centered at $q=\pi$ used to average the QFI to bound $1-F_1$.
    (c) $f_Q(\mathbf{q})$ at finite $M$.
    The trend $f_Q(\mathbf{q}, M \to \infty) \to 0$ captures how the SSH ground state tends to a $k=1$ producible one.}
    \label{fig: ssh}
\end{figure*}

\paragraph{Example: Band insulators}
We first study the Su-Schrieffer-Heeger (SSH) model with staggered on-site mass.
The system is defined by a one-dimensional chain with lattice constant $2a$ (setting $a=1$) and two sites per unit cell located at $x=0$ (the $A$ sublattice) and $x=1$ (the $B$ sublattice) in each unit cell.
The Hamiltonian is
\begin{equation}
\begin{split}
    H = {}&\sum_{m} \left( v\, c^\dagger_{m,A} c_{m,B} + w\, c^\dagger_{m,B} c_{m+1,A} + \text{h.c.} \right) \\
    &+ M \sum_{m} \left( c^\dagger_{m,A} c_{m,A} - c^\dagger_{m,B} c_{m,B} \right),
\end{split}
\label{eq: ssh hamiltonian}
\end{equation}
where $v,w$ are nearest-neighbor hopping strengths, and $M$ is a staggered on-site mass.
We will focus on the case of half filling and zero temperature. 
We know that for $v/M=w/M=0$ the ground state at half filling is $k=1$ producible, since it consists of particles entirely localized on the $B$ sublattice.
Similarly, if $v=0$ or $w=0$ the ground state at half filling is $k=2$ producible, since each particle lives in a linear combination of one orbital on an $A$ site and one orbital on a $B$ site.
Away from these special parameter values, the ground state is not formally $k$-producible for any finite $k$.
This model thus serves as an ideal testbed for our quantitative bound Eq.~\eqref{eq: infidelity bound (main result)}.

To compute the QFI, we use the fact that for the fermion density in band insulators $f_Q(\mathbf{q}) = 4 S(\mathbf{q})$, where $S(\mathbf{q})$ is the static structure factor. 
With regard to experiments, we note that it is necessary to include the factor $V_\mathrm{cell}/N_s$ where $N_s$ is the number of sites in the unit cell and $V_\mathrm{cell}$ is the volume of the unit cell since experimentally $S(\mathbf{q})$ is typically defined as per volume rather than per site~\cite{supp}.
Numerically, we implement the Hamiltonian using the PythTB package, diagonalize the Hamiltonian, and compute $S(\mathbf{q})$ in terms of projection operators onto the occupied states~\cite{PythTB,supp}. 
We further remark that from the projector representation, we can bound the structure factor (and hence QFI) from basic knowledge of the model. 
In particular, for a band insulator with $N_b$ bands and filling fraction $\nu$, the QFI satisfies~\cite{supp}
\begin{equation}
f_Q(\mathbf{q}) \le \frac{4 N_b}{N_s}\,\min(\nu,\, 1-\nu).
\label{eq: filling bound}
\end{equation}

Numerical results for $f_Q(\mathbf{q})$ and associated lower bound on $k=1$ producibility are shown in Fig.~\ref{fig: ssh}.
We note that since the fermions are spinless, we have $\Delta = 1$.
Further, when $M=0$ [Figs.~\ref{fig: ssh}(a) and \ref{fig: ssh}(b)], the QFI certifies entanglement for $\mathbf{q} \in [\pi/2,3\pi/2]$. 
In taking $f_Q(\mathbf{q})$ from this region to contribute to the lower bound of Eq.~\eqref{eq: infidelity bound (main result)} we find that the infidelity of the true state with any $k=1$ producible state is bounded from below to be at least $\sim 6\text{--}10 \times 10^{-3}$.

\paragraph{Example: 1D Hubbard model}
To explore the effect of interactions, we turn next to the 1D Hubbard model.
In this case we have a single site in each unit cell, but two (spin) states per site.  
The Hamiltonian is given by
\begin{equation}
    H = -t\sum_{j=1}^{L-1}\sum_{\sigma=\uparrow,\downarrow}\left(c^\dagger_{j,\sigma}c_{j+1,\sigma} + c^\dagger_{j+1,\sigma}c_{j,\sigma}\right) + U\sum_{j=1}^{L} n_{j,\uparrow}n_{j,\downarrow},
    \label{eq: hubbard hamiltonian}
\end{equation}
where $n_{j,\sigma} = c^\dagger_{j,\sigma}c_{j,\sigma}$, $\sigma \in \{\uparrow,\downarrow\}$, $t$ is the nearest-neighbor hopping amplitude, and $U$ is the interaction strength. 
Note that for $n_j$ the spectral width $\Delta=2$ since there are two spin states per site.
On the other hand, the spin density $S_j = (n_{j,\uparrow} - n_{j,\downarrow})/2$ has width $\Delta = 1$. 
For this reason, we study the QFI and associated bounds arising from both observables. 
Notice that because $S_j$ is a linear combination of the (parity-even) fermion single site densities, the fermionic entanglement bound and infidelity bound of Eq.~\eqref{eq: infidelity bound (main result)} also apply. 

\begin{figure}[t]
    \centering
    \includegraphics[width=\columnwidth]{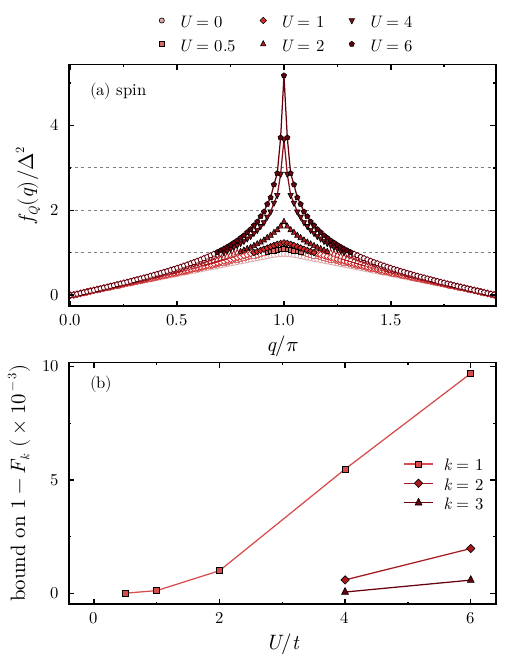}
    \caption{DMRG results of the QFI for the local spin operator $S_j$.
    (a) QFI as a function of Hubbard $U$. 
    Filled markers denote QFI points used to form the $\mathcal{K}$ set to lower bound the infidelity in panel (b).
    (b) Lower bound on the $k$-producible infidelity. 
    Note that as $U$ increases, the lower bound on the $k$-producible infidelity rises.}
    \label{fig: hubbard}
\end{figure}

Our main numerical results (obtained using the ITensor package~\cite{ITensor}) are shown in Fig.~\ref{fig: hubbard}, with full details in the SM~\cite{supp}. 
We note that because of the larger spectral width, the total fermion density at finite momentum does not witness entanglement for any value of $U$ that we studied.
On the other hand, we see in Fig.~\ref{fig: hubbard}(a) that the QFI for the spin density becomes sharply peaked at $q=\pi$ as $U$ increases due to antiferromagnetic fluctuations.
Because of this, the spin density QFI certifies up to at least six-site entanglement for the values of $U$ we studied, consistent with Ref.~\cite{laurell2022magnetic}. 

We next turn to study the implications of our main result Eq.~\eqref{eq: infidelity bound (main result)} on the $k$-infidelity. 
We consider the momenta in Fig.~\ref{fig: hubbard}(a) (filled markers) over which $f_Q(\mathbf{q})$ certifies entanglement at each $U$.
We see in Fig.~\ref{fig: hubbard}(b) that the infidelity bound gives nontrivial constraints on the $k=1,2,3$ infidelity as $U$ increases, up to the upper limit of our density-matrix renormalization group (DMRG) simulation.
We see that the $k$-infidelity is lower bounded to order $10^{-3}$, growing to $10^{-2}$ for the $k=1$ infidelity at $U=6$.
In other words, as $U$ is increased, our lower bound of Eq.~\eqref{eq: infidelity bound (main result)} on the $k$-infidelity of the Hubbard ground state rises.
This gives a precise, quantitative interpretation of the multipartite entanglement in the 1D Hubbard model.

\paragraph{Outlook}
In this Letter we have shown how the momentum dependence of the QFI gives quantitative bounds on the ability to approximate quantum states. 
Our bound Eq.~\eqref{eq: infidelity bound (main result)} shows how the distribution of the QFI in momentum space witnesses the degree of multipartite entanglement. 
Crucially, our results go beyond the known relations between QFI and $k$-producibility in that they give a nontrivial entanglement criterion for fermionic systems which may not be formally $k$-producible for any $k$. 
Furthermore, the $k$-infidelity $1-F_k$ gives a practical, continuous quantifier of multipartite entanglement for many-body quantum systems. 
We applied our results to single-particle band insulators to show that even though the QFI at a single wavevector cannot certify more than bipartite entanglement for the SSH chain, we can still derive quantitatively restrictive bounds on the $1$-infidelity. 
Turning to the more interesting case of the 1D Hubbard model, we show that the peak in the spin structure factor at $q=\pi$ leads to a lower bound on the $k$-infidelity that rises with $U$. 
Generalizing the results of Ref.~\cite{laurell2022magnetic}, we show that by considering the full momentum dependence of the QFI we get quantitative bounds on the $k$-infidelity for $k=1,2,3$ in the range of $U$ simulated.

Our work points toward several interesting questions for future investigation. 
First, we expect our work can be extended to continuum systems by restricting the system to a basis of Wannier functions. 
This would allow us to investigate the QFI bounds on multipartite entanglement in materials such as LiF and diamond~\cite{Balut2026}, as well as in quantum Hall systems by using a basis of symmetric gauge orbitals. 
Second, our results highlight the significance of the $k$-infidelity as a figure of merit for the approximation of states in correlated quantum systems (where a strictly finite $k$-producible approach often gives limited insight). 
It would be interesting to investigate the structure of the optimal $k$-producible approximate states for correlated quantum systems and study how tight the bound of Eq.~\eqref{eq: infidelity bound (main result)} can be. 
Similarly, we expect that the $k$-infidelity and the associated QFI bound can shed light on nontrivial multipartite entanglement in two- and three-dimensional lattice models of topological phases, Mott insulators, and non-Fermi liquids. 
Finally, our work highlights the importance of the wavevector dependence of the QFI. 
If we interpret our results in position space by Fourier transforming, we can see that the $k$-infidelity bound comes from the length scales over which the QFI between sites is the largest. 
A full study of the relationship between the spatial dependence of the QFI and multipartite entanglement length scales is a promising direction for further research.

\paragraph{Note added} During the completion of this work, we became aware of Ref.~\cite{liu2026multiparameter}, which derives a pure state version of our Corollary S2 of the SM.

\paragraph{Acknowledgments}
The authors thank P. Abbamonte, C. Castelnovo, P. Mai, and P. Phillips for helpful discussions.
The authors made use of Claude Opus 5.5 for brainstorming proof strategies and for assistance with tight-binding and DMRG code.
The authors take full responsibility for the scientific content of the paper.
D.B. acknowledges support from the Winston     Churchill Foundation of the United States.
The work of B.B. was supported by the U.S. DOE, Office of Basic Energy Sciences, Grant No. DE-SC0026342.
The authors acknowledge computational support from the TCM, University of Cambridge Department of Physics.

\bibliography{refs.bib}

\end{document}

\title{Supplemental Material for ``Momentum-Dependent Quantum Fisher Information as a Fidelity Bound''}
\author{David Ba{\l}ut}
\email{db2052@cam.ac.uk}
\affiliation{TCM Group, Cavendish Laboratory, University of Cambridge, Cambridge CB3 0HE, United Kingdom}

\author{Barry Bradlyn}
\email{bbradlyn@illinois.edu}
\affiliation{Department of Physics, University of Illinois Urbana-Champaign, Urbana, Illinois 61801, USA}
\affiliation{Anthony J.~Leggett Institute for Condensed Matter Theory, University of Illinois Urbana-Champaign, Urbana, Illinois 61801, USA}

\date{\today}
\maketitle

\setcounter{section}{0}
\setcounter{equation}{0}
\setcounter{figure}{0}
\setcounter{table}{0}
\renewcommand{\thesection}{S\Roman{section}}
\renewcommand{\theequation}{S\arabic{equation}}
\renewcommand{\thefigure}{S\arabic{figure}}
\renewcommand{\thetable}{S\arabic{table}}
\renewcommand{\theHsection}{S\Roman{section}}
\renewcommand{\theHequation}{S\arabic{equation}}
\renewcommand{\theHfigure}{S\arabic{figure}}
\renewcommand{\theHtable}{S\arabic{table}}

\tableofcontents
\clearpage

\section{Overview}
In this Supplemental Material, we rigorously prove our lower bound on the $k$-infidelity and provide numerical details on the example Hamiltonians considered. 
With regard to the lower bound, we will first introduce in Sec.~\ref{sec:notation} the essential notation and definitions for our derivations. 
Then, in Sec.~\ref{sec:proofs} we work toward a proof of the $k$-infidelity bound (Theorem~\ref{theorem: infidelity bound}). 
To do so, in Sec.~\ref{sec:k-prod} we review the proof of Ref.~\cite{CostaDeAlmeida2021} showing that the quantum Fisher information (QFI) witnesses fermionic $k$-producible entanglement. 
Next, in Sec.~\ref{sec:qfi-witness} we show why the QFI computed for local (single site) Hermitian operators at momentum $\mathbf{q}$ is indeed an entanglement witness in the framework of Sec.~\ref{sec:k-prod}. 
Finally, in Sec.~\ref{sec:infidelity} we prove our main result (Theorem~\ref{theorem: infidelity bound}).

With a view to band insulators, in Sec.~\ref{sec:ssh} we show how the QFI is related to the projectors onto occupied single-particle states for free-fermion systems and apply this to the Su-Schrieffer-Heeger (SSH) model. 
To explore the effect of correlations, in Sec.~\ref{sec:hubbard} we show that the spin density operator at finite momentum also serves as an entanglement witness for Theorem~\ref{theorem: infidelity bound} and apply this to the context of the one-dimensional (1D) Hubbard model.
We then explain the numerical details for our density-matrix renormalization group (DMRG) computations. 

\section{Notation and Definitions}\label{sec:notation}
Consider a $d$-dimensional lattice model of fermions on $N$ sites, where the number of fermions is conserved. 
We define a block $\mathbf{b}$, with $|\mathbf{b}|$ sites contained in $\mathbf{b}$. 
Blocks are disjoint and cover the whole lattice, and need not consist of adjacent sites.
\begin{definition}[$k$-producible state]\label{def:kprod}
A $k$-producible state for the fermions is a state $\ket{\phi_k}$ such that
\begin{equation}
    |\phi_k \rangle = \prod_{\mathbf{b}} C_{\mathbf{b}} |0 \rangle,
\end{equation}
where $\ket{0}$ is the vacuum state, $|\mathbf{b}| \le k$ and $C_{\mathbf{b}}$ is an operator made up of linear combinations and products of fermion operators with support only within block $\mathbf{b}$.
\end{definition}
To our knowledge, this definition (in particular its connection to the QFI for fermion models) was first presented in~\cite{CostaDeAlmeida2021}. 
Similarly, we adopt the notion of multipartite entanglement from Ref.~\cite{CostaDeAlmeida2021}:

\begin{definition}
     If a state is $(k+1)$-producible but not $k$-producible, we call it ``$(k+1)$-site entangled.''
     \label{def: k site entanglement}
\end{definition}

Furthermore, following Refs.~\cite{Peschel2003,Friis2013,Banuls2007} we introduce the fermionic reduced state (reduced density matrix) as
\begin{definition}
     \label{def: fermion reduced state}
     Suppose we have a subspace of sites $A$ with $\mathcal{O}_n$ any Hermitian operator acting only on the sites in $A$. 
     The reduced state $\rho_A$ is defined such that
\begin{equation}
    \langle \mathcal{O}_n \rangle_\rho = \langle \mathcal{O}_n \rangle_{\rho_A},
\end{equation}
where $\rho$ is the density matrix of the full state. 
In light of Lemma~\ref{lemma: factorization}, it will become clear that $\rho_A$ is composed of states created by block operators $C_\mathbf{b}$ with $\mathbf{b} \in A$ only. 
\end{definition}

We next define the QFI at finite wavevector associated with a local, Hermitian fermion operator $\mathcal{O}_\mathbf{r}$.

\begin{definition}
     \label{def: electron density QFI}
Let $\mathcal{O}_\mathbf{r}$ be a local, Hermitian fermion operator at site $\mathbf{r}$. 
Let $\mathcal{O}_\mathbf{q} = \sum_\mathbf{r} e^{- i \mathbf{q} \cdot \mathbf{r}} \mathcal{O}_\mathbf{r}$ be the Fourier transform of the operator. 
(For instance, $\mathcal{O}_\mathbf{q} = n_\mathbf{q} =  \sum_{\mathbf{r}} e^{-i \mathbf{q} \cdot \mathbf{r}} n_{\mathbf{r}}$  where $n_{\mathbf{r}} = \sum_\sigma c^\dagger_{\mathbf{r},\sigma}c_{\mathbf{r},\sigma}$ is the electron density at lattice site $\mathbf{r}$.
Note that $\sigma$ runs over all spin and orbital degrees of freedom at site $\mathbf{r}$.)
The QFI of $\mathcal{O}_\mathbf{q}$ is given by
     \begin{equation}
    f_Q(\mathbf{q}) = \frac{F_Q[\mathbf{q}]}{N} = \frac{2}{N} \sum_{n,m} \frac{(p_n -p_m)^2}{p_n + p_m} |\mathcal{O}_{\mathbf{q},nm}|^2,%
    \label{eq: fermion density QFI def}
\end{equation}
where $N$ is the number of sites in the system, $|n\rangle$, $|m\rangle$ are many-body eigenstates of the density matrix, and $p_n,p_m$ are the associated eigenvalues of the density matrix (occupation probabilities).
Equation~\eqref{eq: fermion density QFI def} is true for any density matrix.
For this work we will be most concerned with thermal equilibrium density matrices at temperature $T$.
In this case, Ref.~\cite{Hauke2016} showed that the QFI can be expressed as 
\begin{equation}
f_Q(\mathbf{q}) =\frac{4}{\pi} \int_0^\infty d\omega \tanh(\omega/2T) \, \chi''(\mathbf{q},\omega,T), \label{eq: fermion density QFI def1}
\end{equation}
where 
\begin{equation}
    \chi''(\mathbf{q},\omega,T) = \frac{\pi}{N} \sum_{n,m} (p_n - p_m) |\langle n| \mathcal{O}_{\mathbf{q}} | m \rangle|^2 \delta(\omega + E_n - E_m)
    \label{eq: chi'' lehmann rep}
\end{equation}
is the imaginary part of the electron density response function, and $E_n,E_m$ are the many-body energies of states $\ket{n},\ket{m}$ respectively.
\end{definition}
Though $\mathcal{O}_\mathbf{q}$ is generally not a Hermitian operator, we now briefly show why Def.~\ref{def: electron density QFI} can still provide a real-valued witness of entanglement~\cite{Wang2025,zhou2026quantum}.
\begin{proof}
     To do so, we consider the Hermitian operators
     \begin{align}
          \mathcal{O}_c (\mathbf{q}) &= \sum_{\mathbf{r}} \cos(\mathbf{q}\cdot\mathbf{r})\, \mathcal{O}_{\mathbf{r}}=\frac12(\mathcal{O}_{\mathbf{q}}+\mathcal{O}_{-\mathbf{q}}),\\
          \mathcal{O}_s (\mathbf{q}) &= \sum_{\mathbf{r}} \sin(\mathbf{q}\cdot\mathbf{r})\, \mathcal{O}_{\mathbf{r}} = \frac{i}2(\mathcal{O}_{\mathbf{q}}-\mathcal{O}_{-\mathbf{q}}),\\
          \mathcal{O}_{\mathbf{q}} &= \mathcal{O}_c-i\mathcal{O}_s.
          \label{eq: Oc and Os ops}
     \end{align}
     It follows that because $\mathcal{O}_c$ and $\mathcal{O}_s$ are real and Hermitian,
     \begin{equation}
          |\langle n| \mathcal{O}_{\mathbf{q}}| m \rangle |^2 =|\langle n| \left(\mathcal{O}_c-i\mathcal{O}_s\right)| m \rangle |^2 = |\langle n| \mathcal{O}_c| m \rangle |^2 + |\langle n| \mathcal{O}_s| m \rangle |^2 + i \langle n|\mathcal{O}_c| m \rangle \langle m|\mathcal{O}_s| n \rangle - i \langle n|\mathcal{O}_s| m \rangle \langle m|\mathcal{O}_c| n \rangle.
          \label{eq: finite q QFI as a sum of Os,Oc ops 1}
     \end{equation}
     The final two terms are antisymmetric in $n,m$, and hence will not contribute to the QFI sum in Eq.~\eqref{eq: fermion density QFI def}. 
     In all then, 
     \begin{equation}
          f_Q(\mathbf{q}) = (F_Q[\mathcal{O}_c] + F_Q[\mathcal{O}_s])/N.
          \label{eq: finite q QFI as a sum of Os,Oc ops 2}
     \end{equation}
     Thus, the QFI for a local Hermitian operator at finite wavevector is the sum of the QFI for two Hermitian operators. 
     This shows that the connection of the QFI to the dynamical response function of charge at finite $\mathbf{q}$ (\`a la~\cite{Balut2025,Hauke2016}) is conceptually sound.

     For completeness, we take the example of the fermion density at site $\mathbf{r}$. 
     In this case the $\mathcal{O}_c$ and $\mathcal{O}_s$ operators are given by
     \begin{align}
          \mathcal{O}_c (\mathbf{q}) &=\sum_{\mathbf{r}}\sum_\sigma\cos(\mathbf{q}\cdot\mathbf{r})\,c^\dagger_{\mathbf{r},\sigma}c_{\mathbf{r},\sigma}= \sum_{\mathbf{r}} \cos(\mathbf{q}\cdot\mathbf{r}) n_{\mathbf{r}}=\frac12(n_{\mathbf{q}}+n_{-\mathbf{q}}),\\
          \mathcal{O}_s (\mathbf{q}) &=\sum_{\mathbf{r}}\sum_\sigma\sin(\mathbf{q}\cdot\mathbf{r})\,c^\dagger_{\mathbf{r},\sigma}c_{\mathbf{r},\sigma}= \sum_{\mathbf{r}} \sin(\mathbf{q}\cdot\mathbf{r}) n_{\mathbf{r}} = \frac{i}2(n_{\mathbf{q}}-n_{-\mathbf{q}}),\\
          n_{\mathbf{q}} &= \mathcal{O}_c-i\mathcal{O}_s.
          \label{eq: Oc and Os density ops}
     \end{align}
     Hence, once again $f_Q(\mathbf{q})$ takes the form of Eq.~\eqref{eq: finite q QFI as a sum of Os,Oc ops 2}.
\end{proof}

To conclude this section, it will be helpful for our forthcoming arguments to introduce the spectral width of a Hermitian operator $\mathcal{O}$.
We define: 
\begin{definition}
     For a Hermitian operator $\mathcal{O}$, the spectral width is $\Delta = \lambda_\mathrm{max} - \lambda_\mathrm{min}$, where $\lambda_\mathrm{max}$, $\lambda_\mathrm{min}$ are the maximum and minimum eigenvalues of $\mathcal{O}$ respectively. 
\end{definition}

\section{Proof of Main Result}\label{sec:proofs}

In this section, we build up to the proof of our main result (Sec.~\ref{sec:infidelity}) showing how the QFI bounds the $k$-infidelity.
Along the way, we will prove Theorems~\ref{theorem: k prod entanglement} (Sec.~\ref{sec:k-prod}) and~\ref{theorem: QFI witness} (Sec.~\ref{sec:qfi-witness}) on $k$-producibility and the role of the QFI as an entanglement witness.
While these intermediate results are already known in the literature~\cite{CostaDeAlmeida2021,Friis2013}, they will be useful to review as they play a key role in our arguments. 
We begin with several lemmas (Sec.~\ref{sec:prelim-lemmas}) which are convenient to present early on.

\subsection{Preliminary lemmas}\label{sec:prelim-lemmas}
The lemmas of this section relate to useful algebraic properties of $k$-producible states and operators with support only on isolated blocks.
The properties we deduce here will play an important role in our proofs in Sec.~\ref{sec:infidelity}. 

\begin{lemma}
    \label{lemma: even fermion op commutes with all other fermion ops}
    Let $A$ be a fermion-even operator on a block (such as a linear combination of density operators). 
    Let $B$ be any operator built on fermions on a different block.
    Then
    \begin{equation}
        [A,B] = 0.
    \end{equation}
\end{lemma}
\begin{proof}
    Single fermion operators on different sites anticommute. 
    Passing a single fermion operator through an even number of anticommuting fermions (such as $A$) is therefore a commuting operation. 
    Mathematically, $(-1)^{2n} = 1$ for $n$ a positive integer. 
\end{proof}

\begin{lemma}
    \label{lemma: normal ordering}
    Let $A$ be an operator built from fermion operators in block $\mathbf{b}$. 
    Suppose $|\phi\rangle = D|0\rangle$ and $|\phi'\rangle = D'|0\rangle$, where $D, D'$ are built from fermion operators with support strictly outside of $\mathbf{b}$. 
    Then,
    \begin{equation}
        \langle \phi | A | \phi' \rangle = \langle 0 | A | 0 \rangle \langle \phi | \phi' \rangle.
    \end{equation}
\end{lemma}
\begin{proof}
    Using the anticommutation relations, we can write $A$ in normal-ordered form such that all creation operators are to the left of all annihilation operators.
    This gives
    \begin{equation}
        A = \langle 0 |A|0\rangle + \tilde{A},
    \end{equation}
    where every term in $\tilde{A}$ contains at least one fermion operator. 
    Each term in $\tilde{A}$ has either an annihilation operator in $\mathbf{b}$ on its far right or a creation operator in $\mathbf{b}$ on its far left. 
    Thus, $\tilde{A}$ has vanishing vacuum expectation value. 
For $j \in \mathbf{b}$, note that $c_{j,\sigma}$ anticommutes with every fermion operator not in $\mathbf{b}$. 
Moving it through $D'$ therefore only produces signs on each term of $D'$. 
One can do so until it annihilates $|0\rangle$. 
Hence $c_{j,\sigma}|\phi'\rangle =  c_{j,\sigma} D' |0\rangle \propto D' c_{j,\sigma} |0\rangle = 0$. 
By the same token, $c_{j,\sigma}|\phi\rangle = 0$, the conjugate being $\langle\phi|c_{j,\sigma}^\dagger = 0$. 
As such, every term in $\tilde{A}$ has vanishing matrix element between $\langle\phi|$ and $|\phi'\rangle$ and the vacuum.
Taken together, this implies
    \begin{equation}
        \langle \phi | A | \phi' \rangle = \langle 0 |A|0\rangle \langle \phi  | \phi' \rangle.
    \end{equation}
\end{proof}

\begin{lemma}
    \label{lemma: factorization}
    Consider a state produced by an ordered product of (non-overlapping) block operators $C_\mathbf{b}$.
    (We note that $C_\mathbf{b}$ need not have definite parity, nor do the block operators need to commute, so the order of the product is part of the definition of the state. 
    In this sense it is the most general factorizable state.)
    Mathematically,
    \begin{equation}
        |\Psi \rangle = C_{\mathbf{b}_1} C_{\mathbf{b}_2} \cdots C_{\mathbf{b}_B} |0\rangle.
    \end{equation}
    Let $A_{\mathbf{b}}$ be a parity-even fermion operator on block $\mathbf{b}$. 
    Then
    \begin{equation}
        \langle \Psi| \prod_\mathbf{b} A_\mathbf{b} |\Psi\rangle = \prod_\mathbf{b} \langle 0 | C^\dagger_\mathbf{b}A_\mathbf{b} C_\mathbf{b}|0\rangle.
    \end{equation}
\end{lemma}
\begin{proof}
    Label the blocks $1, \dots, B$ in the order of the product, so $|\Psi\rangle = C_1 C_2 \cdots C_B |0\rangle$. 
    By Lemma~\ref{lemma: even fermion op commutes with all other fermion ops}, $A_\mathbf{b}$ commutes with every operator on a different block $\mathbf{b}' \ne \mathbf{b}$. 
    Because of this fact we are free to write $\prod_\mathbf{b} A_\mathbf{b} = A_1 A_2 \cdots A_B$, and to commute $C_1$ to the left through $A_2 \cdots A_B$. 
Applied to our expectation value, this yields 
    \begin{equation}
        \langle\Psi|\prod_{\mathbf{b}}A_{\mathbf{b}}|\Psi\rangle = \langle\chi|\left(C_1^\dagger A_1 C_1\right) A_2\cdots A_B|\chi\rangle, \qquad |\chi\rangle = C_2 \cdots C_B |0\rangle.
    \end{equation}
    Since neither $\langle\chi|$ nor $A_2\cdots A_B|\chi\rangle$ contains operators on block $1$, we can apply Lemma~\ref{lemma: normal ordering} to find
    \begin{equation}
        \langle\Psi|\prod_{\mathbf{b}}A_{\mathbf{b}}|\Psi\rangle
        =\langle 0|C_1^\dagger A_1C_1|0\rangle\;\langle\chi|A_2\cdots A_B|\chi\rangle.
    \end{equation}
    The last factor has the same form as our starting expression, now only on the remaining $B-1$ blocks. 
    Applying our argument recursively yields
    \begin{equation}
        \langle\Psi|\prod_{\mathbf{b}}A_{\mathbf{b}}|\Psi\rangle = \prod_\mathbf{b} \langle 0 | C^\dagger_\mathbf{b}A_\mathbf{b} C_\mathbf{b}|0\rangle.
    \end{equation}
\end{proof}

\begin{corollary}
    \label{corollary: block variances}
    Let $|\Psi\rangle$ be as in Lemma~\ref{lemma: factorization}, with each block operator normalized, $\langle 0 | C_\mathbf{b}^\dagger C_\mathbf{b} | 0 \rangle = 1.$
    Let each $\mathcal{O}_\mathbf{b}$ be a real linear combination of Hermitian, parity-even fermion operators with support only on $\mathbf{b}$. 
    Define
    $|\phi_\mathbf{b}\rangle = C_\mathbf{b}|0\rangle, \quad \langle X \rangle_\mathbf{b} = \langle \phi_\mathbf{b} | X | \phi_\mathbf{b} \rangle,$ and $\mathcal{O} = \sum_\mathbf{b} \mathcal{O}_\mathbf{b}.$
    Then
    \begin{equation}
        \text{Var}_{|\Psi\rangle}[\mathcal{O}] \equiv \bra{\Psi}\mathcal{O}^2\ket{\Psi}-\bra{\Psi} \mathcal{O}\ket{\Psi}^2 = \sum_\mathbf{b} \text{Var}_\mathbf{b}[\mathcal{O}_\mathbf{b}] \equiv \sum_\mathbf{b} \left(\langle \mathcal{O}_\mathbf{b}^2\rangle_\mathbf{b}-\langle \mathcal{O}_\mathbf{b}\rangle_\mathbf{b}^2\right).
    \end{equation}
\end{corollary}
\begin{proof}
    As defined, 
    \begin{equation}
        \text{Var}_{|\Psi\rangle}[\mathcal{O}] = \sum_{\mathbf{b},\mathbf{b'}} \text{Cov}[\mathcal{O}_\mathbf{b}, \mathcal{O}_\mathbf{b'}] = \sum_{\mathbf{b},\mathbf{b'}} \left( \langle \Psi | \mathcal{O}_\mathbf{b} \mathcal{O}_\mathbf{b'} | \Psi \rangle - \langle \Psi | \mathcal{O}_\mathbf{b} | \Psi \rangle \langle \Psi | \mathcal{O}_\mathbf{b'} | \Psi \rangle \right).
    \end{equation}
    The conditions of Lemma~\ref{lemma: factorization} apply, and we use normalization of the $C$ operators, 
 \begin{align}
    \text{Var}_{|\Psi\rangle}[\mathcal{O}] &= \sum_{\mathbf{b}} \left( \langle 0| C^\dagger_\mathbf{b} \mathcal{O}_\mathbf{b}^2 C_\mathbf{b} |0\rangle - \langle 0| C^\dagger_\mathbf{b} \mathcal{O}_\mathbf{b} C_\mathbf{b} |0\rangle^2 \right) \\
    &\quad + \sum_{\mathbf{b} \ne \mathbf{b}'} \left(\langle 0| C^\dagger_\mathbf{b} \mathcal{O}_\mathbf{b} C_\mathbf{b} |0\rangle \langle 0| C^\dagger_{\mathbf{b}'} \mathcal{O}_{\mathbf{b}'} C_{\mathbf{b}'} |0\rangle - \langle 0| C^\dagger_\mathbf{b} \mathcal{O}_\mathbf{b} C_\mathbf{b} |0\rangle \langle 0| C^\dagger_{\mathbf{b}'} \mathcal{O}_{\mathbf{b}'} C_{\mathbf{b}'} |0\rangle \right) \\
    &= \sum_{\mathbf{b}} \text{Var}_\mathbf{b}[\mathcal{O}_\mathbf{b}].
\end{align}
\end{proof}
\subsection{Entanglement in producible fermionic states}\label{sec:k-prod}

Next, we will specify how we define and quantify entanglement in $k$-producible fermionic states. 
To do so, we must introduce two lemmas:

 \begin{lemma}
        \label{lemma: entanglement factorization}
        Let $|\phi\rangle$ be a normalized state built on block $\mathbf{b}$. 
        Suppose we bipartition the block as $\mathbf{b} = \mathbf{b}_1 \sqcup \mathbf{b}_2$. 
        The reduced state on partition $\mathbf{b}_1$ has zero entanglement entropy iff $|\phi\rangle = C_\mathbf{b_1} C_\mathbf{b_2} |0\rangle$.
    \end{lemma}
    \begin{proof}
        Suppose $|\phi\rangle = C_\mathbf{b_1} C_\mathbf{b_2} |0\rangle$. 
        For any operator $X$ on $\mathbf{b}_1$, Lemma~\ref{lemma: normal ordering} gives $\langle\phi|X|\phi\rangle = \langle 0|C_\mathbf{b_1}^\dagger X C_\mathbf{b_1}|0\rangle\,\langle 0|C_\mathbf{b_2}^\dagger C_\mathbf{b_2}|0\rangle$. 
        Now recall from our definition Def.~\ref{def: fermion reduced state} that for the reduced state $\rho_\mathbf{b_1}$ we have $\langle \phi | X | \phi \rangle = \text{Tr}\left(\rho_\mathbf{b_1} X \right)$. 
As such, we know $\rho_\mathbf{b_1} \propto C_\mathbf{b_1}|0\rangle\langle 0|C_\mathbf{b_1}^\dagger$. 
Upon normalization the reduced state is written as $\rho_\mathbf{b_1} = |\alpha \rangle \langle \alpha |$ and as such $S(\rho_\mathbf{b_1}) = 0$. 

To complete the proof, we must show also that $S(\rho_\mathbf{b_1}) = 0$ implies a state of block products. 
Begin by letting $I$ denote arbitrary occupation configurations of $|I|$ fermions on $\mathbf{b}_1$ and likewise $J$ for $\mathbf{b}_2$. 
We can write $|\phi\rangle$ as such $|\phi\rangle = \sum_{I,J}\psi_{IJ}\,C_I^\dagger C_J^\dagger|0\rangle$.
In this sense, a block operator is a linear combination of $C_I^\dagger$. 
We now consider the singular value decomposition (SVD) of $\psi_{IJ}$.
That is, $\psi_{IJ} = \sum_n \sigma_n u_{In} v_{nJ}$ where $\sigma_n > 0$.
We now obtain the reduced state by tracing out the $J$ states
\begin{equation}
    (\rho_{\mathbf{b}_1})_{II'} = \sum_J\psi_{IJ}\,\psi^*_{I'J}= \sum_{n,m}\sigma_n\sigma_m\,u_{In}u^*_{I'm}\sum_J v_{nJ}v^*_{mJ} = \sum_n\sigma_n^2\,u_{In}u^*_{I'n}.
\end{equation}
One can also check this from considering $\langle \phi | X | \phi \rangle$ and with help of Lemma~\ref{lemma: normal ordering} showing that indeed $\langle \phi | X | \phi \rangle = \text{Tr} ( \rho_{\mathbf{b}_1} X )$. 
With the reduced state in hand, the entropy of the state is conveniently given since we are in the SVD form: $S = -\sum_n \sigma_n^2 \log(\sigma_n^2)$. 
Since $\sum_n \sigma_n^2 = 1$, $S=0$ only when $\sigma_n=1$ for a single $n$: $\psi_{IJ} = u_{I1}v_{1J}$. 
This means that the state is a product of block operators as such
\begin{equation}
    |\phi\rangle = \Big(\sum_I u_{I1}C_I^\dagger\Big)\Big(\sum_J v_{1J}C_J^\dagger\Big)|0\rangle = C_{\mathbf{b}_1}C_{\mathbf{b}_2}|0\rangle.
\end{equation}
    \end{proof}

    \begin{lemma}
    \label{lemma: vacuum equality}
    Consider $C$, $C'$ made of operators on block $\mathbf{b}$ such that $C|0\rangle = C'|0\rangle$. 
    Now suppose $D$ is an operator made of fermions not on $\mathbf{b}$, and let $|\xi\rangle = D |0\rangle$. 
    Then, 
    \begin{equation}
        C |\xi \rangle = C' |\xi\rangle.
    \end{equation}
\end{lemma}
\begin{proof}
    Let $E = C - C'$. 
    Consider $\big\|E|\xi\rangle\big\|^2 = \langle\xi|E^\dagger E|\xi\rangle$. 
    Applying Lemma~\ref{lemma: normal ordering} we find 
    \begin{equation}
        \big\|E|\xi\rangle\big\|^2 = \langle 0 | E^\dagger E | 0 \rangle \langle \xi | \xi \rangle.
    \end{equation}
    By definition $E|0\rangle = 0$ and thus $\big\|E|\xi\rangle\big\|^2 = 0$.
\end{proof}

Using these lemmas, we now argue that $(k+1)$-site entangled states must have nonzero entanglement entropy across bipartitions.
In particular, we have

\begin{theorem}
     \label{theorem: k prod entanglement}
     In every $(k+1)$-producible representation of a $(k+1)$-site entangled state (see Def.~\ref{def: k site entanglement}), there is at least one block of $k+1$ sites whose block state $C_\mathbf{b}|0\rangle$ is entangled across every bipartition of the block, meaning that for each bipartition both partitions have reduced states with nonzero entanglement entropy.
\end{theorem}
\begin{proof}
     We will argue by contradiction. 
     That is, suppose every $k+1$ block of sites in the state has some bipartition $R$ such that there is zero entanglement entropy in the subregion. 
     We will show that this will lead to a contradiction in which the state must then be $k$-producible.

     Let $|\Psi\rangle = C_{\mathbf b_1}C_{\mathbf b_2}\cdots C_{\mathbf b_B}|0\rangle$ be a normalized state which is $(k+1)$-producible but not $k$-producible. 
     Applying Lemma~\ref{lemma: factorization} with the identity operator makes clear we can normalize block operators without changing the state. 
     That is, $1 = \langle\Psi|\Psi\rangle = \prod_{i}\langle 0|C_{\mathbf b_i}^\dagger C_{\mathbf b_i}|0\rangle$.
    We may now define $|\phi_\mathbf{b_i} \rangle = C_\mathbf{b_i}|0\rangle$ such that $\langle \phi_\mathbf{b_i} | \phi_\mathbf{b_i} \rangle = 1$. 
    Now suppose every $k+1$ size block has a nonempty partition $R$ whose reduced state has zero entanglement entropy. 
    Then by Lemma~\ref{lemma: entanglement factorization}, we can factorize the block state $\ket{\phi_{\mathbf{b}_i}}$ with $\mathbf{b_1}_i = R_i$ and $\mathbf{b_2}_i = \mathbf{b}_i \setminus R_i$ as
    \begin{equation}
        |\phi_{\mathbf{b}_i}\rangle = C_{\mathbf{b}_i}|0\rangle = A_{R_i} B_{(\mathbf{b}_i \setminus R_i)} |0\rangle.
    \end{equation}

   Using Lemma~\ref{lemma: vacuum equality}, this means we can rewrite the state $\ket{\Psi}$ as
    \begin{equation}
        |\Psi\rangle = \prod_i A_{R_i} B_{(\mathbf{b}_i \setminus R_i)}|0\rangle,
    \end{equation}
    which shows that $\ket{\Psi}$ is by definition at most a $k$-producible state since each $R_i$ is nonempty. 
    Thus we have a contradiction. 
\end{proof}

\subsection{$f_Q(\mathbf{q})$ as a witness of entanglement}\label{sec:qfi-witness}
We now prove, in the spirit of Ref.~\cite{CostaDeAlmeida2021}, that the QFI $f_Q(\mathbf{q})$ associated with a local operator, such as $n_\mathbf{q}$, is a witness of $(k+1)$-site entanglement. 
Here we apply the entanglement bound to finite $\mathbf{q}$, building on the prior work of Refs.~\cite{Wang2025,zhou2026quantum}.
In particular, we show that
\begin{theorem}
     \label{theorem: QFI witness}
     For any $k$-producible state $f_Q(\mathbf{q}) \le k \Delta^2$. 
     Thus, if $f_Q(\mathbf{q}) > k \Delta^2$, then the state is at least $(k+1)$-site entangled.
\end{theorem}
\begin{proof}
     The QFI is convex in mixed states~\cite{Hyllus2012}; thus, for every $k$-producible state, the maximum QFI is attained by some $k$-producible pure state. 
    As such, if we can show that the maximum QFI of any $k$-producible state is bounded from above, then we immediately have a lower bound on the QFI for a $(k+1)$-entangled state.
    
    For normalized $|\Psi\rangle$ rescale each $C_\mathbf{b}$ such that $\langle 0 | C_\mathbf{b}^\dagger C_\mathbf{b} | 0 \rangle = 1$ (see the proof of Theorem~\ref{theorem: k prod entanglement}). 
     We now apply Lemma~\ref{lemma: factorization}:
\begin{equation}
    f_Q(\mathbf{q}) \le \frac{4}{N} \left( \text{Var}_{|\Psi\rangle}[\mathcal{O}_c(\mathbf{q})]+ \text{Var}_{|\Psi\rangle}[\mathcal{O}_s(\mathbf{q})]\right),
\end{equation}
and Corollary~\ref{corollary: block variances}
\begin{align}
    f_Q(\mathbf{q}) &\le \frac{4}{N} \sum_{\mathbf{b}} \left( \text{Var}_\mathbf{b}[\mathcal{O}_{c,\mathbf{b}}(\mathbf{q})] + \text{Var}_\mathbf{b}[\mathcal{O}_{s,\mathbf{b}}(\mathbf{q})] \right).
\end{align}
We recall that the following will work in any case where $\mathcal{O}(\mathbf{q}) = \mathcal{O}_c(\mathbf{q}) - i \mathcal{O}_s(\mathbf{q})$ is the Fourier transform of any site-local, parity-even, Hermitian operator. 
We now rewrite $\mathcal{O}_{c/s}(\mathbf{q}) = \sum_{\mathbf{b}} \mathcal{O}_{c/s,\mathbf{b}}(\mathbf{q})$ with $\mathcal{O}_{c,\mathbf{b}}(\mathbf{q}) = \sum_{\mathbf{r}\in\mathbf{b}} \cos(\mathbf{q}\cdot\mathbf{r})\, \mathcal{O}_{\mathbf{r}}$ and $\mathcal{O}_{s,\mathbf{b}}(\mathbf{q}) = \sum_{\mathbf{r}\in\mathbf{b}} \sin(\mathbf{q}\cdot\mathbf{r})\, \mathcal{O}_{\mathbf{r}}$.
Thereby, the spectral widths $\lambda_\mathrm{max} - \lambda_\mathrm{min}$ of these block operators are $\Delta \sum_{\mathbf{r}\in\mathbf{b}} |\cos(\mathbf{q}\cdot\mathbf{r})|$ and $\Delta \sum_{\mathbf{r}\in\mathbf{b}} |\sin(\mathbf{q}\cdot\mathbf{r})|$ for $\mathcal{O}_{c,\mathbf{b}}$ and $\mathcal{O}_{s,\mathbf{b}}$ respectively. 

Now use the Popoviciu bound for variances which states that $\text{Var}_\mathbf{b}[\mathcal{O}_{c,\mathbf{b}}(\mathbf{q})] \le \big(\lambda_\mathrm{max} - \lambda_\mathrm{min}\big)^2/4$~\cite{betterBoundOnVariances}. 
Thus our $f_Q(\mathbf{q})$ upper bound now reads
\begin{align}
    f_Q(\mathbf{q}) &\le \frac{\Delta^2}{N} \sum_{\mathbf{b}} \left[ \Big( \sum_{\mathbf{r}\in\mathbf{b}} |\cos(\mathbf{q}\cdot\mathbf{r})| \Big)^2 + \Big( \sum_{\mathbf{r}\in\mathbf{b}} |\sin(\mathbf{q}\cdot\mathbf{r})| \Big)^2 \right] \\
    &= \frac{\Delta^2}{N} \sum_{\mathbf{b}} \Big| \sum_{\mathbf{r}\in\mathbf{b}} \big( |\cos(\mathbf{q}\cdot\mathbf{r})| + i |\sin(\mathbf{q}\cdot\mathbf{r})| \big) \Big|^2.
\end{align}
Lastly, we use the triangle inequality and the fact that $\sum_\mathbf{b} |\mathbf{b}| = N$ to arrive at an upper bound on the QFI for a $k$-producible state,
\begin{equation}
    f_Q(\mathbf{q}) \le \frac{\Delta^2}{N} \sum_\mathbf{b} |\mathbf{b}|^2 \le k \Delta^2 \frac{1}{N} \sum_\mathbf{b} |\mathbf{b}| = k \Delta^2.
\end{equation}
Thus, if $f_Q(\mathbf{q}) > k \Delta^2$, the state is at least $(k+1)$-site entangled.
\end{proof}

\subsection{Main result: Bound on infidelity}\label{sec:infidelity}
We begin with some preliminary definitions relevant to this theorem. 
\begin{definition}
     A $k$-producible mixed state is defined as such 
     \begin{equation}
         \rho_k = \sum_j p_j\, |\phi_j\rangle\langle\phi_j|,
     \end{equation}
     where each $|\phi_j\rangle$ is a $k$-producible state.
\end{definition}
We also define the Uhlmann fidelity as in Ref.~\cite{BengtssonZyczkowski2006},
\begin{definition}
     \label{def: uhlamm fidelity}
     Suppose $\rho$ and $\rho_k$ are density matrices on the Hilbert space $\mathcal{H}$. 
     We take $|\Psi\rangle$ and $|\Phi\rangle$ to be purifications of $\rho$ and $\rho_k$ respectively on an enlarged Hilbert space $\mathcal{H} \to \mathcal{H} \otimes \mathcal{H}_\mathrm{anc}$. 
     The fidelity is the maximal overlap over all possible purifications
     \begin{equation*}
          \mathcal{F}(\rho,\rho_k) = \sup_{\Psi, \Phi}|\langle \Psi|\Phi \rangle|^2 = \left(\text{Tr}\sqrt{\sqrt{\rho}\,\rho_k\sqrt{\rho}}\right)^2.
     \end{equation*}
\end{definition}

With these definitions in mind, our main result is

\begin{theorem}
     \label{theorem: infidelity bound}
     Consider a set of wavevectors $\mathcal{K}$, each of which is an allowed momentum in the $N$-site system with periodic boundary conditions.
     Suppose there are $|\mathcal{K}|$ momenta in the set.
     Consider the average QFI over this set $\overline{f_Q}(\mathcal{K}) = \frac{1}{|\mathcal{K}|} \sum_{\mathbf{q} \in \mathcal{K}} f_Q(\mathbf{q})$. 
     Further, let $F_{k'}$ be the (Uhlmann) fidelity between the true ground state $\rho$ and a $k'$-producible state $\rho_{k'}$ defined as $F_{k'} \equiv \mathcal{F}(\rho,\rho_{k'})$.
     If $\overline{f_Q}(\mathcal{K}) \ge k' \Delta^2$, the QFI average over this set bounds the ``infidelity'' ($1 - F_{k'}$) as such
     \begin{equation*}
1-F_{k'} \ge \frac{|\mathcal{K}|}{4N}\left(\frac{\sqrt{\overline{f_Q}(\mathcal{K})}}{\Delta}-\sqrt{F_{k'}\,k'}\right)^{2} \ge \frac{|\mathcal{K}|}{4N}\left(\frac{\sqrt{\overline{f_Q}(\mathcal{K})}}{\Delta}-\sqrt{k'}\right)^{2}.
\end{equation*}
\end{theorem}
\begin{proof}
     We begin with a lemma on the QFI and its connection to purified states~\cite{escher2012quantum}.
     \begin{lemma}
    \label{lemma: purification QFI}
    Let $\rho$ be a mixed state and $\mathcal{O}$ a Hermitian operator both on the same Hilbert space $\mathcal{H}$. 
    Consider $|\Psi\rangle$ a purification of $\rho$ on an enlarged Hilbert space $\mathcal{H} \otimes \mathcal{H}_\mathrm{anc}$ and $G \equiv \mathcal{O} \otimes \mathbf{1} - \mathbf{1} \otimes h$ with $h$ any Hermitian operator on the ancilla Hilbert space $\mathcal{H}_\mathrm{anc}$. 
    Then the QFI $F_Q[\rho,\mathcal{O}]$ for the operator $\mathcal{O}$ in state $\rho$ satisfies 
    \begin{equation}
        F_Q[\rho,\mathcal{O}] \le 4 \text{Var}_\Psi G.
    \end{equation}
\end{lemma} 
\begin{proof}
Let $\rho_\theta = e^{- i \theta \mathcal{O}} \rho e^{i \theta \mathcal{O}}$ such that by definition of the QFI~\cite{braunstein1994statistical}
    \begin{equation}
    \mathcal{F}(\rho_\theta, \rho_{\theta + d\theta}) = 1 - \frac{F_Q[\rho,\mathcal{O}]}{4} d\theta^2 + \ldots.
    \label{eq: QFI relation to Fidelity}
    \end{equation}
    Consider the state $|\Psi_\theta\rangle = e^{-i \theta G} |\Psi\rangle$.
    We will show below that $\ket{\Psi_\theta}$ is a purification of $\rho_\theta$ given that $\Psi$ is a purification of $\rho$.
    Assuming this fact for now, 
    it follows then from the definition of the fidelity in Def.~\ref{def: uhlamm fidelity} that 
    \begin{equation}
        \mathcal{F}(\rho_\theta, \rho_{\theta + d\theta}) \ge |\langle \Psi_\theta | \Psi_{\theta + d\theta} \rangle |^2,
        \label{eq: theoremS3 fidelity and purifications}
    \end{equation}
    since the fidelity between two density matrices is the maximum over all purifications. 
    Let us now expand the right-hand side of Eq.~\eqref{eq: theoremS3 fidelity and purifications}, 
    \begin{equation}
        |\langle \Psi_\theta | \Psi_{\theta + d\theta} \rangle |^2 = |\langle \Psi| e^{i G d\theta}|\Psi\rangle|^2 = \big|\langle \Psi | 1 - i G d\theta - \frac{1}{2} G^2 d\theta^2\big | \Psi \rangle|^2 + \ldots = 1 - \text{Var}_\Psi G d\theta^2 + \ldots.
    \end{equation}
    Now comparing the definition of fidelity in terms of the QFI, Eq.~\eqref{eq: QFI relation to Fidelity}, 
    \begin{equation}
        1 - \frac{F_Q[\rho,\mathcal{O}]}{4} d\theta^2 \ge 1 - \text{Var}_\Psi G d\theta^2 \implies F_Q[\rho,\mathcal{O}] \le 4\,\text{Var}_\Psi G.
    \end{equation}

    All that is left is to prove our claim that $|\Psi_\theta\rangle = e^{-i \theta G} |\Psi\rangle$ is a purification of $\rho_\theta$ given $\Psi$ is a purification of $\rho$. 
    To see this, first note that a purification of $\rho$ always exists (see Lemma 9.2 of Ref.~\cite{BengtssonZyczkowski2006}). 
Further, the condition for a state to be a purification of $\rho$ is that upon tracing out our ancilla we arrive at $\rho$. 
Mathematically, $\text{Tr}_\mathrm{anc} |\Psi\rangle\langle\Psi| = \rho$. 
Now let us show this is also the case for $\Psi_\theta$ and $\rho_\theta$. 
By introducing a set of complete orthonormal states on the ancilla Hilbert space $|j\rangle$ we compute the trace
    \begin{equation}
        \text{Tr}_\mathrm{anc} |\Psi_\theta \rangle \langle \Psi_\theta | = \text{Tr}_\mathrm{anc} \left(e^{- i \theta G} |\Psi\rangle \langle \Psi | e^{i \theta G}\right) = e^{- i \theta \mathcal{O}} \left[\sum_j \left(\mathbf{1} \otimes \langle j | e^{i \theta h}\right) |\Psi \rangle \langle \Psi | \left(\mathbf{1} \otimes e^{- i \theta h} |j\rangle \right)\right]e^{i \theta \mathcal{O}}.
    \end{equation}
    Now since $h$ is Hermitian, $e^{i \theta h}$ is unitary. 
    As such, $e^{- i \theta h} |j\rangle$ is also a complete orthonormal set of states on $\mathcal{H}_\mathrm{anc}$. 
    Thus, 
    \begin{equation}
        \text{Tr}_\mathrm{anc} |\Psi_\theta \rangle \langle \Psi_\theta |= e^{- i \theta \mathcal{O}} \left[\sum_j \left(\mathbf{1} \otimes \langle j | e^{i \theta h}\right) |\Psi \rangle \langle \Psi | \left(\mathbf{1} \otimes e^{- i \theta h} |j\rangle \right)\right]e^{i \theta \mathcal{O}} = e^{-i \theta \mathcal{O}} \text{Tr}_\mathrm{anc} |\Psi\rangle \langle \Psi| e^{i \theta \mathcal{O}} = e^{- i \theta \mathcal{O}} \rho e^{i \theta \mathcal{O}} = \rho_\theta,
    \end{equation}
    which shows that $|\Psi_\theta \rangle$ is the purification of $\rho_\theta$ as claimed.
    This concludes the proof of Lemma~\ref{lemma: purification QFI}.
\end{proof}

 Continuing with the proof of Theorem~\ref{theorem: infidelity bound}, we introduce one final lemma to connect variances to the fidelity:

\begin{lemma}
    \label{lemma: hermitian variance and fidelity}
    Let $G$ be a Hermitian operator and $|\Psi\rangle, |\Phi \rangle$ normalized states. 
    Further define $\eta \equiv |\langle \Psi| \Phi \rangle|^2$.
    Then,
        \begin{equation}
            \sqrt{\text{Var}_\Psi G}\ \le \sqrt{\eta}\|G\Phi\|+\|G\|\sqrt{1-\eta} \le \|G\Phi\|+\|G\|\sqrt{1-\eta},
        \end{equation}
    where $\|G\|$ denotes the operator norm $\|G\| = \sup_{\ket{\psi}}\sqrt{\bra{\psi}G^\dag G\ket{\psi}}$.
\end{lemma}
\begin{proof}
    We first decompose $\ket{\Psi}$ into components parallel and orthogonal to $\ket{\Phi}$.
    First we fix the overall phase of $\ket{\Psi}$ such that $\sqrt{\eta} = \langle \Phi | \Psi \rangle$.
    Then we have $|\Psi\rangle = \sqrt{\eta} |\Phi\rangle + \sqrt{1-\eta} |\chi\rangle$, where $|\chi\rangle$ is a state orthogonal to $|\Phi\rangle$.
    We will use this decomposition to evaluate the variance.
    First note that for any operator and state, $\text{Var}_\Psi G \le \|G \Psi\|^2$. 
Now plug in the representation of $\Psi$ in terms of $\Phi$ and $\chi$, and apply the triangle inequality
    \begin{equation}
        \|G\Psi\| \le \sqrt{\eta}\| G \Phi \| + \sqrt{1-\eta} \|G \chi \|.
    \end{equation}
    Now, from the definition of the operator norm, $\| G \chi \| \le \| G \|$. 
    Thus we have that
    \begin{equation}
        \sqrt{\text{Var}_\Psi G} \le \|G\Psi\| \le \sqrt{\eta}\| G \Phi \| + \sqrt{1-\eta} \|G \| \le \| G \Phi \| + \sqrt{1-\eta} \|G \|.
    \end{equation}
\end{proof}
We can combine Lemmas~\ref{lemma: purification QFI} and \ref{lemma: hermitian variance and fidelity} to derive a useful corollary that upper bounds the quantum Fisher information,

\begin{corollary}
    \label{cor: mixed state var}
    Let $\rho_{k'} = \sum_j p_j\, |\phi_j\rangle\langle\phi_j|$ be $k'$-producible, and $\rho$ an arbitrary density matrix.
    Choose purifications $|\Phi\rangle = \sum_j \sqrt{p_j} |\phi_j\rangle \otimes |j\rangle$ of $\rho_{k'}$ and $|\Psi\rangle$ of $\rho$ such that the fidelity is $F_{k'} \equiv \mathcal{F}(\rho,\rho_{k'}) = |\langle \Psi|\Phi \rangle|^2$ (that is, $\ket{\Phi}$ and $\ket{\Psi}$ are optimal purifications). 
    Take $h$ in Lemma~\ref{lemma: purification QFI} to be $h = \sum_j m_j |j \rangle \langle j|$ where $m_j = \langle \phi_j | \mathcal{O}|\phi_j\rangle$, and let $W$ be the spectral width of $\mathcal{O}$. 
    Then for $G=\mathcal{O}\otimes\mathbf{1}-\mathbf{1}\otimes h$ we have
    \begin{equation}
        \tfrac12\sqrt{F_Q[\rho,\mathcal O]}\;\le\;\sqrt{\mathrm{Var}_\Psi G}\;\le\;\sqrt{F_{k'}}\sqrt{\sum_j p_j\,\mathrm{Var}_{\phi_j}\mathcal O}\;+\;\sqrt{1-F_{k'}}\;W.
    \end{equation}
\end{corollary}
\begin{proof}
    With these choices of purifications, $\eta$ in Lemma~\ref{lemma: hermitian variance and fidelity} is just the fidelity, $\eta = F_{k'}$.
    This implies that
    \begin{equation}
        \sqrt{\mathrm{Var}_\Psi G}\;\le\;\sqrt{F_{k'}}\,\|G\Phi\|+\sqrt{1-F_{k'}}\,\|G\|.
    \end{equation}
    Notice that, by construction, $\bra{\Phi}G\ket{\Phi}=0$ and so $\| G \Phi\|^2 = \sum_j p_j \text{Var}_{\phi_j}\mathcal{O}$. 
    Next, for $\|G\|$ we use that the action of $G$ on the ancilla states $j$ is diagonal, and define $\{\lambda\}$ to be the set of eigenvalues of $\mathcal{O}$. 
    Hence, $\|G\|=\max_{\lambda,j}|\lambda-m_j|$.
    $m_j$ is a convex linear combination of $\lambda$'s, so $\lambda_\mathrm{min} \le m_j \le \lambda_\mathrm{max}$.
    This implies that $\|G\|  = \max_{\lambda,j}|\lambda-m_j| \le W$ where $W$ is the spectral width of $\mathcal{O}$. 
Thus we have
    \begin{equation}
        \sqrt{\mathrm{Var}_\Psi G}\;\le\;\sqrt{F_{k'}}\sqrt{\sum_j p_j\,\mathrm{Var}_{\phi_j}\mathcal O}\;+\;\sqrt{1-F_{k'}}\;W.
    \end{equation}
    Finally, we apply Lemma~\ref{lemma: purification QFI} giving
    \begin{equation}
        \tfrac12\sqrt{F_Q[\rho,\mathcal O]}\;\le\;\sqrt{\mathrm{Var}_\Psi G}\;\le\;\sqrt{F_{k'}}\sqrt{\sum_j p_j\,\mathrm{Var}_{\phi_j}\mathcal O}\;+\;\sqrt{1-F_{k'}}\;W.
    \end{equation}
\end{proof}

To complete the proof of Theorem~\ref{theorem: infidelity bound}, we will need to exploit one final fact about the spectrum of local operators $\mathcal{O}_\mathbf{r}$.
Since $\mathcal{O}_\mathbf{r}$ has support only on site $\mathbf{r}$ and is fermion parity even, 
 we have the fact that for all $\mathbf{r} \neq \mathbf{r'}$, $[\mathcal{O}_\mathbf{r},\mathcal{O}_\mathbf{r'}] = 0$.
 Given this, we can simultaneously diagonalize every $\mathcal{O}_\mathbf{r}$ in a basis of joint eigenstates $|n\rangle$.
 In other words, we can write $\mathcal{O}_\mathbf{r} |n\rangle = \nu_\mathbf{r} |n\rangle$ for every $\mathbf{r}$. 
 Taking the Fourier transform using the fact that $\ket{n}$ are joint eigenstates, we have $\mathcal{O}_\mathbf{q} |\mathbf{n}\rangle = \nu_\mathbf{q} |\mathbf{n}\rangle$ where $\nu_\mathbf{q} = \left(\sum_\mathbf{r} e^{-i \mathbf{q} \cdot \mathbf{r}} \nu_\mathbf{r}\right)$.
 Thus, since $\mathcal{O}_\mathbf{r}$ have spectral width $\Delta$ we have
\begin{align}
    \label{eq: parseval}
    \sum_{\mathbf q\in\mathcal{K}}\big|\nu_{\mathbf q}-\nu'_{\mathbf q}\big|^2
    &\le \sum_{\mathbf q}\big|\nu_{\mathbf q}-\nu'_{\mathbf q}\big|^2
    = \sum_{\mathbf r,\mathbf r'}\big(\nu_{\mathbf r}-\nu'_{\mathbf r}\big)\big(\nu_{\mathbf r'}-\nu'_{\mathbf r'}\big)^*\sum_{\mathbf q}e^{-i\mathbf q\cdot(\mathbf r-\mathbf r')} \nonumber\\
    &= N\sum_{\mathbf r,\mathbf r'}\big(\nu_{\mathbf r}-\nu'_{\mathbf r}\big)\big(\nu_{\mathbf r'}-\nu'_{\mathbf r'}\big)^*\delta_{\mathbf r\mathbf r'}
    = N\sum_{\mathbf r}\big|\nu_{\mathbf r}-\nu'_{\mathbf r}\big|^2
    \le N\left(N\Delta^2\right).
\end{align}

We now make use of the above to complete the proof of the theorem. 
Without loss of generality, we can write any purification of our $k'$-producible mixed state $\rho_{k'}$ as $|\Phi\rangle = \sum_j \sqrt{p_j} |\phi_j\rangle \otimes |j\rangle$ where the $|j\rangle$ are a set of orthonormal states on the ancilla's Hilbert space. 
Next, we can write $m_j$ from Corollary~\ref{cor: mixed state var} as $m_{\mathbf q,j}=\langle\phi_j|\mathcal{O}_{\mathbf q}|\phi_j\rangle=m^c_{\mathbf q,j}-i\,m^s_{\mathbf q,j}$. 
We make a similar choice of our $G$ operator as in Corollary~\ref{cor: mixed state var},
\begin{equation}\label{eq:G-decomp}
    G_{c,\mathbf q}=\mathcal O_c(\mathbf q)\otimes\mathbf 1-\mathbf 1\otimes\sum_jm^c_{\mathbf q,j}|j\rangle\langle j|,\qquad G_{s,\mathbf q}=\mathcal O_s(\mathbf q)\otimes\mathbf 1-\mathbf 1\otimes\sum_jm^s_{\mathbf q,j}|j\rangle\langle j|.
\end{equation}
Apply Lemma~\ref{lemma: purification QFI} giving 
\begin{equation}
    F_Q[\rho,\mathcal O_c(\mathbf q)]\le4\,\mathrm{Var}_\Psi G_{c,\mathbf q},\qquad F_Q[\rho,\mathcal O_s(\mathbf q)]\le4\,\mathrm{Var}_\Psi G_{s,\mathbf q},
\end{equation}
where $\ket{\Psi}$ is the purification of $\rho$ that maximizes the overlap with $\ket{\Phi}$. 
We use Lemma~\ref{lemma: hermitian variance and fidelity} (recalling $\mathrm{Var}_\Psi G=\langle G^2\rangle_\Psi-\langle G\rangle_\Psi^2\le\|G\Psi\|^2$) so that we have for the mixed-state QFI at $\mathbf{q}$
\begin{equation}\label{eq:single_q_bound}
    Nf_Q(\mathbf q)=F_Q[\rho,\mathcal O_c(\mathbf q)]+F_Q[\rho,\mathcal O_s(\mathbf q)]\le4\Big(\mathrm{Var}_\Psi G_{c,\mathbf q}+\mathrm{Var}_\Psi G_{s,\mathbf q}\Big)\le4\Big(\|G_{c,\mathbf q}\Psi\|^2+\|G_{s,\mathbf q}\Psi\|^2\Big).
\end{equation}
We now average both sides of Eq.~\eqref{eq:single_q_bound} over $\mathcal{K}$ so that we have
\begin{equation}
    \frac{N|\mathcal{K}|}{4}\,\overline{f_Q}(\mathcal{K})\le\sum_{\mathbf q\in\mathcal{K}}\Big(\|G_{c,\mathbf q}\Psi\|^2+\|G_{s,\mathbf q}\Psi\|^2\Big).
\end{equation}
Recall also from Lemma~\ref{lemma: hermitian variance and fidelity} that we can write
\begin{equation}
    \|G\Psi\|\le\sqrt{F_{k'}}\,\|G\Phi\|+\sqrt{1-F_{k'}}\,\|G\chi\|,
\end{equation}
where again $\Phi$ is the purification of $\rho_{k'}$. 
Using Minkowski's inequality, we can deduce then that
\begin{equation}\label{eq:need_to_eliminate_states}
    \sqrt{\frac{N|\mathcal{K}|}{4}\,\overline{f_Q}(\mathcal{K})} \le \sqrt{F_{k'}}\sqrt{\sum_{\mathbf q\in\mathcal{K}}\Big(\|G_{c,\mathbf q}\Phi\|^2+\|G_{s,\mathbf q}\Phi\|^2\Big)} + \sqrt{1-F_{k'}}\sqrt{\sum_{\mathbf q\in\mathcal{K}}\Big(\|G_{c,\mathbf q}\chi\|^2+\|G_{s,\mathbf q}\chi\|^2\Big)}.
\end{equation}
Our choice of $h$ (see Corollary~\ref{cor: mixed state var}) and the results of Theorem~\ref{theorem: QFI witness} allow us to rewrite the $\ket{\Phi}$ terms as
\begin{equation}
    \|G_{c,\mathbf q}\Phi\|^2+\|G_{s,\mathbf q}\Phi\|^2=\sum_jp_j\Big(\mathrm{Var}_{\phi_j}\mathcal O_c(\mathbf q)+\mathrm{Var}_{\phi_j}\mathcal O_s(\mathbf q)\Big)\le\frac N4\Delta^2k',
\end{equation}
since $\rho_{k'}$ is $k'$-producible.
Summing over $\mathcal{K}$ then gives
\begin{equation}\label{eq:phi_terms}
    \sqrt{F_{k'}}\sqrt{\sum_{\mathbf q\in\mathcal{K}}\Big(\|G_{c,\mathbf q}\Phi\|^2+\|G_{s,\mathbf q}\Phi\|^2\Big)}\ \le\ \sqrt{F_{k'}}\,\sqrt{|\mathcal{K}|\,\frac N4\Delta^2k'}\ =\ \sqrt{F_{k'}}\,\frac{\Delta}{2}\sqrt{k'N|\mathcal{K}|}.
\end{equation}

We now turn our attention to the $G\chi$ terms in Eq.~\eqref{eq:need_to_eliminate_states}. 
Once again we consider the simultaneous eigenbasis of all local $\mathcal{O}_\mathbf{r}$ ($\mathcal{O}_{\mathbf r}|\mathbf n\rangle=\nu_{\mathbf r}|\mathbf n\rangle$) to represent the $|\chi\rangle$ state. 
That is,
\begin{equation}
    |\chi\rangle=\sum_{\mathbf n,j}c_{\mathbf n,j}\,|\mathbf n\rangle\otimes|j\rangle,\qquad\sum_{\mathbf n,j}|c_{\mathbf n,j}|^2=\langle\chi|\chi\rangle=1.
\end{equation}
With the sine and cosine operators acting on the eigenstates $\ket{\mathbf{n}}$ as
\begin{align}
\mathcal O_c(\mathbf q)|\mathbf n\rangle&=\sum_{\mathbf r}\cos(\mathbf q\cdot\mathbf r)\,\nu_{\mathbf r}\,|\mathbf n\rangle=\mathrm{Re}\,\nu_{\mathbf q}\,|\mathbf n\rangle, &
\mathcal O_s(\mathbf q)|\mathbf n\rangle&=\sum_{\mathbf r}\sin(\mathbf q\cdot\mathbf r)\,\nu_{\mathbf r}\,|\mathbf n\rangle=-\mathrm{Im}\,\nu_{\mathbf q}\,|\mathbf n\rangle.
\intertext{All together,}
G_{c,\mathbf q}|\chi\rangle&=\sum_{\mathbf n,j}c_{\mathbf n,j}\,\big(\mathrm{Re}\,\nu_{\mathbf q}-m^c_{\mathbf q,j}\big)\,|\mathbf n\rangle\otimes|j\rangle, &
G_{s,\mathbf q}|\chi\rangle&=\sum_{\mathbf n,j}c_{\mathbf n,j}\,\big(-\mathrm{Im}\,\nu_{\mathbf q}-m^s_{\mathbf q,j}\big)\,|\mathbf n\rangle\otimes|j\rangle,\\
\|G_{c,\mathbf q}\chi\|^2&=\sum_{\mathbf n,j}|c_{\mathbf n,j}|^2\big(\mathrm{Re}\,\nu_{\mathbf q}-m^c_{\mathbf q,j}\big)^2, &
\|G_{s,\mathbf q}\chi\|^2&=\sum_{\mathbf n,j}|c_{\mathbf n,j}|^2\big(\mathrm{Im}\,\nu_{\mathbf q}+m^s_{\mathbf q,j}\big)^2.
\end{align}
Notice that $\big(\mathrm{Re}\,\nu_{\mathbf q}-m^c_{\mathbf q,j}\big)^2+\big(\mathrm{Im}\,\nu_{\mathbf q}+m^s_{\mathbf q,j}\big)^2=\big|\nu_{\mathbf q}-m_{\mathbf q,j}\big|^2$ so we can rewrite the norms over $\chi$ in the same suggestive form
\begin{equation}
    \|G_{c,\mathbf q}\chi\|^2+\|G_{s,\mathbf q}\chi\|^2=\sum_{\mathbf n,j}|c_{\mathbf n,j}|^2\,\big|\nu_{\mathbf q}-m_{\mathbf q,j}\big|^2,
\end{equation}
\begin{equation}
    \sum_{\mathbf q\in\mathcal{K}}\Big(\|G_{c,\mathbf q}\chi\|^2+\|G_{s,\mathbf q}\chi\|^2\Big)=\sum_{\mathbf n,j}|c_{\mathbf n,j}|^2\Big(\sum_{\mathbf q\in\mathcal{K}}\big|\nu_{\mathbf q}-m_{\mathbf q,j}\big|^2\Big).
\end{equation}

We apply Eq.~\eqref{eq: parseval} for $n$ and $j$ fixed. 
That is, %
$\sum_{\mathbf q\in\mathcal{K}}\big|\nu_{\mathbf q}-m_{\mathbf q,j}\big|^2 \le N^2 \Delta^2$,
so that we have,
\begin{equation}
    \sum_{\mathbf q\in\mathcal{K}}\Big(\|G_{c,\mathbf q}\chi\|^2+\|G_{s,\mathbf q}\chi\|^2\Big)\le N^2\Delta^2\sum_{\mathbf n,j}|c_{\mathbf n,j}|^2=N^2\Delta^2.
\end{equation}
Thus, for the $\chi$ terms,
\begin{equation}\label{eq:chi-terms}
    \sqrt{1-F_{k'}}\sqrt{\sum_{\mathbf q\in\mathcal{K}}\Big(\|G_{c,\mathbf q}\chi\|^2+\|G_{s,\mathbf q}\chi\|^2\Big)}\ \le\ \sqrt{1-F_{k'}}\,N\Delta.
\end{equation}

Combining Eqs.~\eqref{eq:need_to_eliminate_states}, \eqref{eq:phi_terms} and \eqref{eq:chi-terms} yields the bound 
\begin{equation}
    \sqrt{\frac{N|\mathcal{K}|}{4}\,\overline{f_Q}(\mathcal{K})}\le\sqrt{F_{k'}}\,\frac\Delta2\sqrt{k'N|\mathcal{K}|}+\sqrt{1-F_{k'}}\,N\Delta \le\,\frac\Delta2\sqrt{k'N|\mathcal{K}|}+\sqrt{1-F_{k'}}\,N\Delta,
\end{equation}
or
\begin{equation}
    \frac{|\mathcal{K}|}{4N}\Big(\frac{\sqrt{\overline{f_Q}(\mathcal{K})}}{\Delta}-\sqrt{k'}\Big)^2 \le\ 1-F_{k'},
\end{equation}
for $\overline{f_Q}(\mathcal{K}) \ge k' \Delta^2$.
This is the statement of Theorem~\ref{theorem: infidelity bound}.
\end{proof}

\section{Band Insulators and SSH Model}\label{sec:ssh}
\subsection*{Connection to static structure factor}
For free-band insulators, it has been shown in Ref.~\cite{Balut2026} that $f_Q(\mathbf{q}) = 4 S(\mathbf{q})$. 
We review this fact now. 
The static charge structure factor is defined as 
\begin{equation}
S(\mathbf{q}) =\Big(\langle n_{-\mathbf q}\,n_{\mathbf q}\rangle-\langle n_{-\mathbf q}\rangle\langle n_{\mathbf q}\rangle\Big)/N.
\label{eq: structure factor def}
\end{equation}
The subtlety now is to carefully define $n_\mathbf{q}$. 
Suppose we have Bravais lattice vectors $\mathbf{R}$ with sites in the unit cell labeled by $\alpha$ with position relative to $\mathbf{R}$ notated as $\boldsymbol\tau_\alpha$. 
We thus have $n_{\mathbf R,\alpha}=\sum_{\sigma}c^\dagger_{\mathbf R,\alpha,\sigma}c_{\mathbf R,\alpha,\sigma}$.
Given $\psi_\alpha$ is the real-space tight-binding orbital wave function, we write the density as 
\begin{equation}
    n(\mathbf r)=\sum_{\mathbf R,\alpha}|\psi_\alpha(\mathbf r-\mathbf R-\boldsymbol\tau_\alpha)|^2\,n_{\mathbf R,\alpha}.
\end{equation}
Thus, defining the form factor $\tilde\phi_\alpha(\mathbf q)=\int d^dr\,e^{-i\mathbf q\cdot\mathbf r}|\psi_\alpha(\mathbf r)|^2$ we obtain by shifting $\mathbf{r} \to \mathbf{r} + \mathbf{R} + \boldsymbol\tau_\alpha$,
\begin{equation}
    n_{\mathbf q}=\int d^dr\,e^{-i\mathbf q\cdot\mathbf r} n(\mathbf r)=\sum_{\mathbf R,\alpha}\tilde\phi_\alpha(\mathbf q)\,e^{-i\mathbf q\cdot(\mathbf R+\boldsymbol\tau_\alpha)}\,n_{\mathbf R,\alpha}.
\end{equation}
Notice that just as in Eq.~\eqref{eq: Oc and Os ops}, we can write $n_\mathbf{q} = \mathcal{O}_c(\mathbf{q}) - i \mathcal{O}_s(\mathbf{q})$ 
with
\begin{align}
    \mathcal{O}_c(\mathbf q) &= \sum_{\mathbf R,\alpha} \mathrm{Re}\!\left[\tilde\phi_\alpha(\mathbf q)\, e^{-i\mathbf q\cdot(\mathbf R+\boldsymbol\tau_\alpha)}\right] n_{\mathbf R,\alpha},\\
    \mathcal{O}_s(\mathbf q) &= -\sum_{\mathbf R,\alpha} \mathrm{Im}\!\left[\tilde\phi_\alpha(\mathbf q)\, e^{-i\mathbf q\cdot(\mathbf R+\boldsymbol\tau_\alpha)}\right] n_{\mathbf R,\alpha}.
\end{align}
Since orbital wave functions are normalized, it follows that the form factors $\tilde{\phi}_\alpha (\mathbf{q})$ will have modulus at most one. 
Hence, in the same way as Eqs.~\eqref{eq: finite q QFI as a sum of Os,Oc ops 1} and \eqref{eq: finite q QFI as a sum of Os,Oc ops 2}:
\begin{equation}
    f_Q(\mathbf q)=\frac{F_Q[\mathcal O_c]+F_Q[\mathcal O_s]}{N}=\frac4N\Big(\mathrm{Var}[\mathcal O_c]+\mathrm{Var}[\mathcal O_s]\Big)=\frac4N\Big(\langle n_{-\mathbf q}n_{\mathbf q}\rangle-\langle n_{-\mathbf q}\rangle\langle n_{\mathbf q}\rangle\Big)=4S(\mathbf q),
\end{equation}
where we used that $\langle n_{-\mathbf q}n_{\mathbf q}\rangle=\langle(\mathcal O_c+i\mathcal O_s)(\mathcal O_c-i\mathcal O_s)\rangle=\langle\mathcal O_c^2\rangle+\langle\mathcal O_s^2\rangle$ and $\langle n_{-\mathbf q}\rangle\langle n_{\mathbf q}\rangle=\big(\langle\mathcal O_c\rangle+i\langle\mathcal O_s\rangle\big)\big(\langle\mathcal O_c\rangle-i\langle\mathcal O_s\rangle\big)=\langle\mathcal O_c\rangle^2+\langle\mathcal O_s\rangle^2$.

\subsection*{Projector representation}

We also note that $S(\mathbf{q})$, as defined in Eq.~\eqref{eq: structure factor def}, can also be written in terms of normalized cell-periodic Bloch states $|u_{\mathbf{k},n}\rangle$ as such~\cite{Onishi2025}
\begin{align}
f_Q = 4 S(\mathbf{q}) &= \frac{4V_\mathrm{cell}}{N_s} \int \frac{d^d \mathbf{k}}{(2\pi)^d} \sum_{a \le n_\mathrm{occ}} \sum_{b > n_\mathrm{occ}} \left| \langle u_{a,\mathbf{k}} | u_{b,\mathbf{k}+\mathbf{q}} \rangle \right|^2\\
&=  \frac{4V_\mathrm{cell}}{N_s} \int_{\mathrm{BZ}} \frac{\mathrm{d}^d \boldsymbol{k}}{(2\pi)^d} \, \operatorname{Tr}\!\left[ P(\boldsymbol{k}) \big( P(\boldsymbol{k}) - P(\boldsymbol{k}+\boldsymbol{q}) \big) \right]\\
&=  \frac{4V_\mathrm{cell}}{N_s} \int_{\mathrm{BZ}} \frac{\mathrm{d}^d \boldsymbol{k}}{(2\pi)^d} \, \operatorname{Tr}\!\left[ P(\boldsymbol{k}) \big(1 - P(\boldsymbol{k}+\boldsymbol{q}) \big) \right],
\end{align}
where $P(\mathbf k)=\sum_{a\le n_\mathrm{occ}}|u_{a,\mathbf k}\rangle\langle u_{a,\mathbf k}|$, $V_\mathrm{cell}$ is the volume of the unit cell, and $N_s$ is the number of sites in the unit cell. 
With regard to experiments, we note that it is necessary to include the factor $V_\mathrm{cell}/N_s$ since experimentally $S(\mathbf{q})$ is typically defined as per volume rather than per site. 

\subsection*{Bounds on the QFI for band insulators}
We can derive a $\mathbf{q}$-independent upper bound from occupancy and number of bands. 
Since for a projector $P^2 = P$ and the trace is cyclic,
\begin{equation}
    \operatorname{Tr}[P(1-P')]=\operatorname{Tr}[P\,P\,(1-P')]=\operatorname{Tr}[P\,(1-P')\,P] \le \operatorname{Tr}[P],
\end{equation}
in a similar way 
\begin{equation}
    \operatorname{Tr}[P(1-P')]=\operatorname{Tr}[(1-P')P(1-P')] \le \operatorname{Tr}[1-P'].
\end{equation}
Applying this to the structure factor considering that $\int_{\mathrm{BZ}} \frac{\mathrm{d}^d \boldsymbol{k}}{(2\pi)^d} = 1/V_\mathrm{cell}$ one arrives at
\begin{equation*}
    f_Q(\mathbf{q}) \le 4 \frac{N_b}{N_s} \min \left(\nu, 1-\nu\right),
\end{equation*}
where $N_b$ is the number of bands and $\nu= N_\mathrm{occ}/N_b$ with $N_\mathrm{occ}$ the number of occupied bands. 

\subsection*{SSH Model}
We look at the SSH model for two sites per unit cell (rather than two orbitals on one site). 
We place the sites at $x_{m,A} = 2m \, a$ and $x_{m,B} = (2m+1)\,a$ with $m$ an integer and $a$ the lattice spacing.
The tight-binding Hamiltonian is given by
\begin{equation*}
    H = \sum_{m} \left( v\, c^\dagger_{m,A} c_{m,B} + w\, c^\dagger_{m,B} c_{m+1,A} + \text{h.c.} \right) + M\left(c^\dagger_{m,A} c_{m,A} - c^\dagger_{m,B} c_{m,B}\right).
\end{equation*}
Defining the Bloch operators $c_{k,a} = N_\mathrm{cells}^{-1/2} \sum_{m} e^{-ik x_{m,a}} c_{m,a}$, one has $H = \sum_{k} \Psi_k^\dagger\, h(k)\, \Psi_k$ with $\Psi_k = (c_{k,A}, c_{k,B})^T$, $k \in [-\pi/2a, \pi/2a)$, and
\begin{equation*}
    h(k) = \begin{pmatrix} M & v e^{ik} + w e^{-ik} \\ v e^{-ik} + w e^{ik} & -M \end{pmatrix}.
\end{equation*}
So the bands are given by
\begin{equation*}
    E_\pm(k) = \pm \sqrt{v^2 + w^2 + 2 v w \cos 2k + M^2}.
\end{equation*}

We will focus on the QFI for the density operator in the half-filled ground state of the model.
Since each site can hold one spinless electron, the density operator $n_\mathbf{r}$ has spectral width $\Delta=1$.
Note that if we chose to formulate this model with two orbitals on each site (making each site equivalent) then $\Delta = 2$ and $N_s = 1$. 
When considering the site entanglement of the models, having two orbitals per site then changes the upper bound on the QFI. 
As we will see below, only with $\Delta=1$ can $f_Q/\Delta^2$ certify site entanglement.

\begin{figure}[H]
    \centering
    \includegraphics[width=\textwidth]{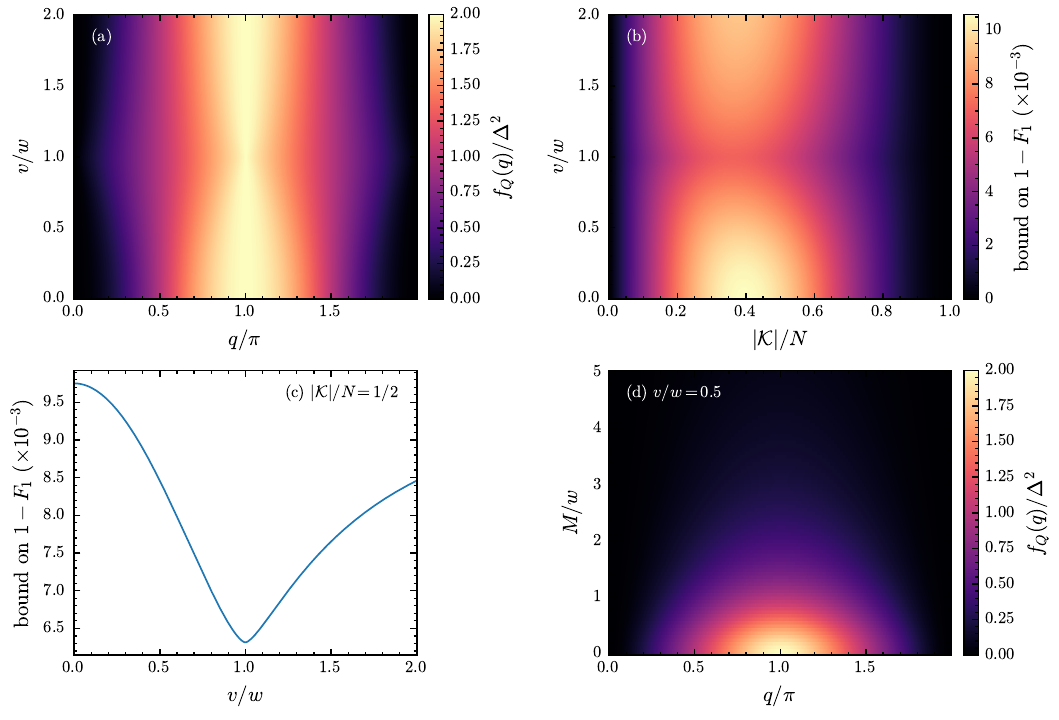}
    \caption{$f_Q(\mathbf{q})$ and the infidelity bound for the SSH model with $N = 2000$.
    (a) $f_Q(q)/\Delta^2$ as a function of $q$ and $v/w$.
    (b) Momentum-averaged lower bound (Theorem~\ref{theorem: infidelity bound}) on $1 - F_1$ considering the averaging set $\mathcal{K} = [\pi - \delta, \pi + \delta]$.
    (c) Cut of panel (b) at $|\mathcal{K}|/N = 1/2$.
    (d) $f_Q(q)/\Delta^2$ for the SSH model at fixed $v/w=0.5$ as a function of wavevector $q$ and staggered mass $M/w$.}
    \label{fig:ssh four panel}
\end{figure}

We numerically compute the structure factor [and hence $f_Q(\mathbf{q})$] with the projector representation using PythTB~\cite{PythTB}. 
The results are shown in Figs.~\ref{fig:ssh four panel}(a)--\ref{fig:ssh four panel}(c) for $M=0$. 
Lastly, in panel (d) we consider the effect of large $M$ which is known to drive the model to a $k=1$-producible site-localized state. 

\section{1D Hubbard Model and Numerics}\label{sec:hubbard}

To study interacting systems we consider the 1D Hubbard model at half filling (and fixed particle number)
\begin{equation*}
    H = -t\sum_{j=1}^{L-1}\sum_{\sigma=\uparrow,\downarrow}\left(c^\dagger_{j,\sigma}c_{j+1,\sigma} + c^\dagger_{j+1,\sigma}c_{j,\sigma}\right) + U\sum_{j=1}^{L} n_{j,\uparrow}n_{j,\downarrow}.
\end{equation*}
In studying the QFI, we will consider two observables. 
The first is the lattice electron density as we have focused on for the entirety of this Letter. 
The second is the spin on each site. 
Both are, respectively, given by
\begin{equation}\label{eq:hubbard_ops}
    n_j = n_{j,\uparrow} + n_{j,\downarrow}, \quad S^z_j = \tfrac12\left(n_{j,\uparrow} - n_{j,\downarrow}\right).
\end{equation}

With Fourier representations
\begin{equation*}
    n_q = \sum_{j=1}^{L} e^{-iqj}\, n_j, \qquad S^z_q = \sum_{j=1}^{L} e^{-iqj}\, S^z_j = \tfrac12\left(n_{q,\uparrow} - n_{q,\downarrow}\right).
\end{equation*}
As such, for the fermion density we have $\Delta_n = 2$ and for the spin operator $\Delta_S = 1$. 
Notice that the spin operator at wavevector $\mathbf{q}$ is again just a sum of local parity-even Hermitian operators. 
As such, the theorems proved previously also apply to $S_z(\mathbf{q})$. 
The goal of this section will be to study the QFI of these operators in the 1D Hubbard model using DMRG. 

\subsection*{DMRG implementation}

We computed quantities using DMRG as follows: the dynamical structure factor (DSF) is computed by considering the connected correlator (where $c$ denotes the center site of the chain of length $L$)
\begin{equation}
    C(j,t) = \langle A_j(t) A_c\rangle - \langle A_j\rangle\langle A_c\rangle = e^{iE_0 t}\,\langle\psi_0|\,\delta A_j\, e^{-iHt}\,\delta A_c\,|\psi_0\rangle,
\end{equation}
with $\delta A_j = A_j - \langle A_j\rangle$, where $e^{-iHt}$ was approximated by Trotterization with time steps of size $\delta t$. 
Here, $A$ is either charge or spin as defined in Eq.~\eqref{eq:hubbard_ops}. 
We numerically implement the Fourier transform as such. 
In particular, we note that dynamics were computed to max time $t_\text{max}$.
To account for this fact, we add a Gaussian windowing function $W(t)$ which smoothly tends $W(t) C(q,t)$ toward zero near $t\to t_\text{max}$, similarly to Refs.~\cite{White2008,Pereira2012,Gohlke2017}. 
(Whereas $W(t) \to 1$ would effectively give hard boundary conditions which may introduce oscillations.
In Fig.~\ref{fig:Sqw overview} c1-c6 we validate this implementation of dynamics.)
\begin{align}
     C(q,t) &= \sum_{j=1}^{L} e^{-iq(j-c)}\, C(j,t),\\
     S(q,\omega) &= \int_{-\infty}^{\infty} dt\, e^{i\omega t}\, C(q,t) \approx \int_{-t_{\max}}^{t_{\max}} dt\, e^{i\omega t}\, W(t)\, C(q,t), \qquad W(t) = e^{-t^2/2\sigma^2},\quad \sigma = t_{\max}/2.5,\quad |\omega| < \pi/\delta t, \label{eq: dsf def}
\end{align}
where $C(j,t)$ for $t < 0$ is obtained by evolving $\delta A_c|\psi_0\rangle$ backward in time. 
Since $C(q,t)$ is sampled at time spacing $\delta t$, the transform is periodic in $\omega$ with period $2\pi/\delta t$, so we restrict the $\omega$ window to a single period $|\omega| < \pi/\delta t$; otherwise, spectral weight is double-counted. 

\subsection*{Numerical results}

Numerics were performed with $L = 128$ sites, $t_{\max} = 32$, time step $\delta t = \min(0.1, 0.8/U)$ and maximum bond dimension 800. 
All numerics were implemented with the ITensor package in Julia~\cite{ITensor}. 
We found convergence between the runs with bond dimension $400$ and bond dimension $800$. 
In particular, the maximum relative change in the QFI between these two calculations was $\sim 10^{-3}$ and occurred at $U=0$.

\begin{figure}
    \includegraphics[width=\textwidth]{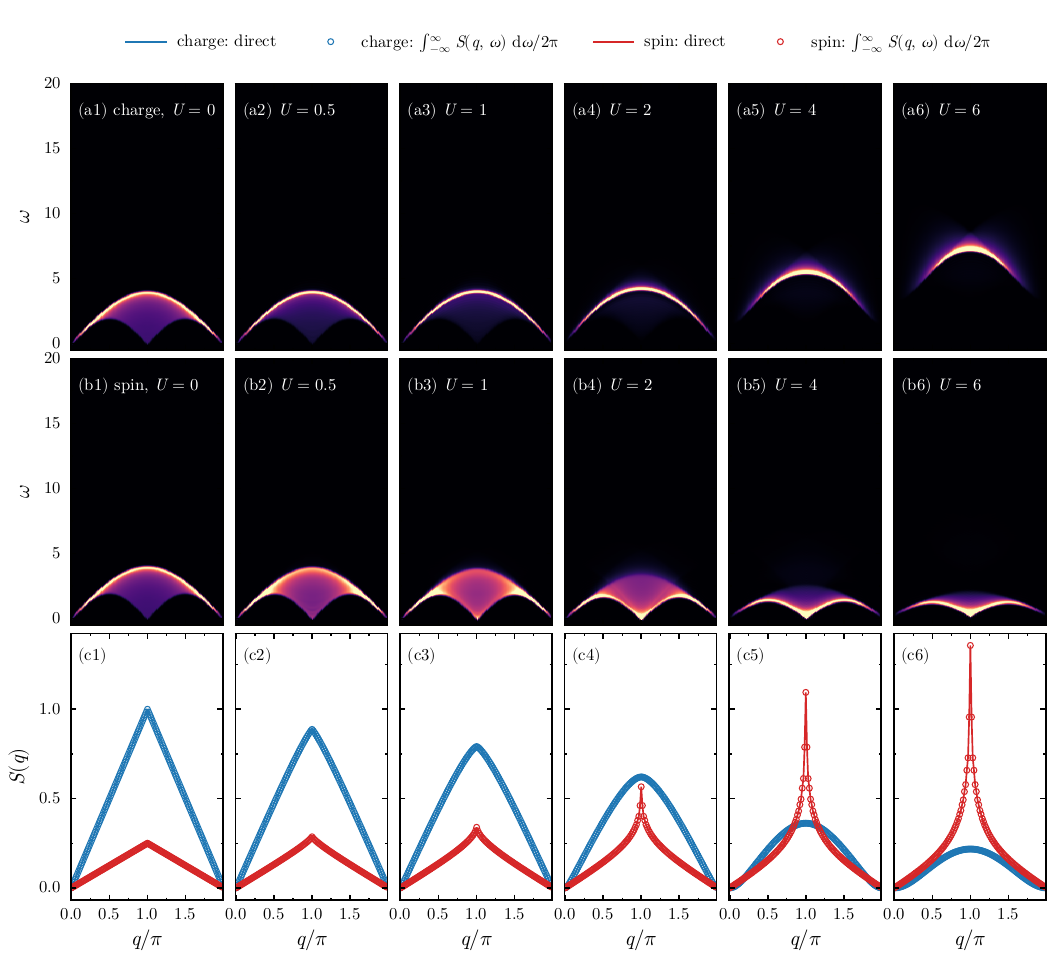}
    \caption{Charge (a) and spin (b) $S(q,\omega)$ for $U = 0, 0.5, 1, 2, 4, 6$.
    (c) $S(q)$ computed directly from the ground state via Eq.~\eqref{eq: DMRG direct S(q)} (lines) and Riemann summation of our implementation of $S(q,\omega)$ (circles).}
    \label{fig:Sqw overview}
\end{figure}

Since $S(q) = \int \frac{d\omega}{2\pi}\, S(q,\omega)$, a natural test of the Trotterized dynamics is to integrate (via a Riemann sum) the DSF over frequency and compare it to $S(q)$ as computed from the ground state via
\begin{equation}
     S(q) = \sum_{j} e^{-iq(j-c)}\, C_{jc}(t = 0).
     \label{eq: DMRG direct S(q)}
\end{equation}
The results of the comparison are in Fig.~\ref{fig:Sqw overview}.

\begin{figure}
    \centering
    \includegraphics[width=\textwidth]{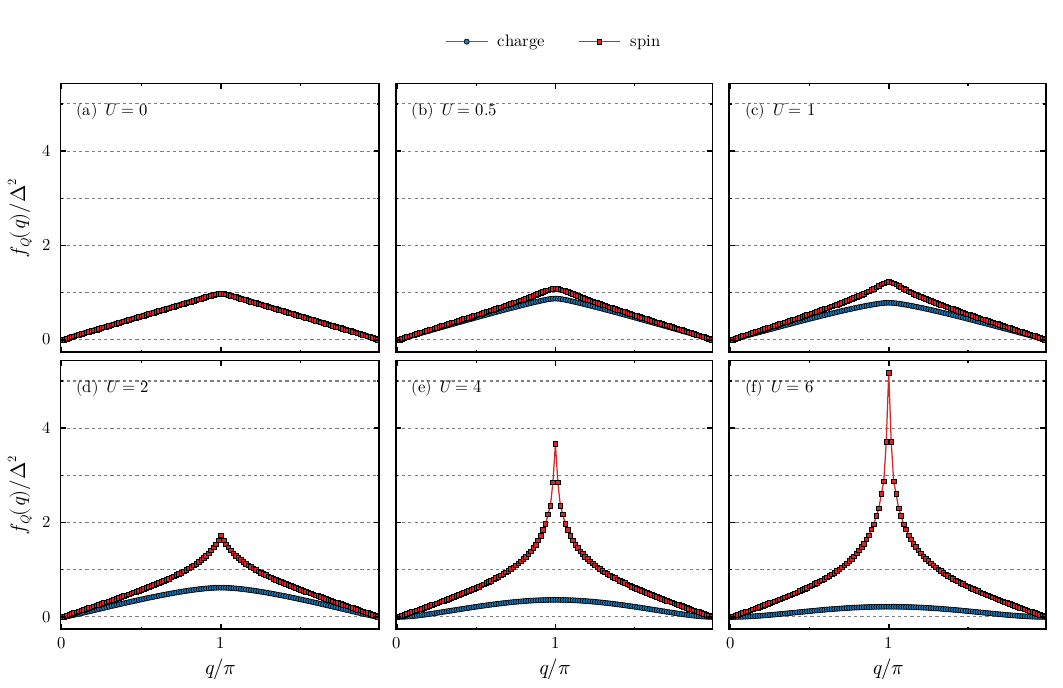}
    \caption{$f_Q(q)/\Delta^2$ for charge ($\Delta = 2$, blue circles) and spin ($\Delta = 1$, red squares) at $T = 0.1$, for (a)--(f) $U = 0, 0.5, 1, 2, 4, 6$.}
    \label{fig:qfi compare}
\end{figure}

\begin{figure}[H]
    \centering
    \includegraphics[width=\textwidth]{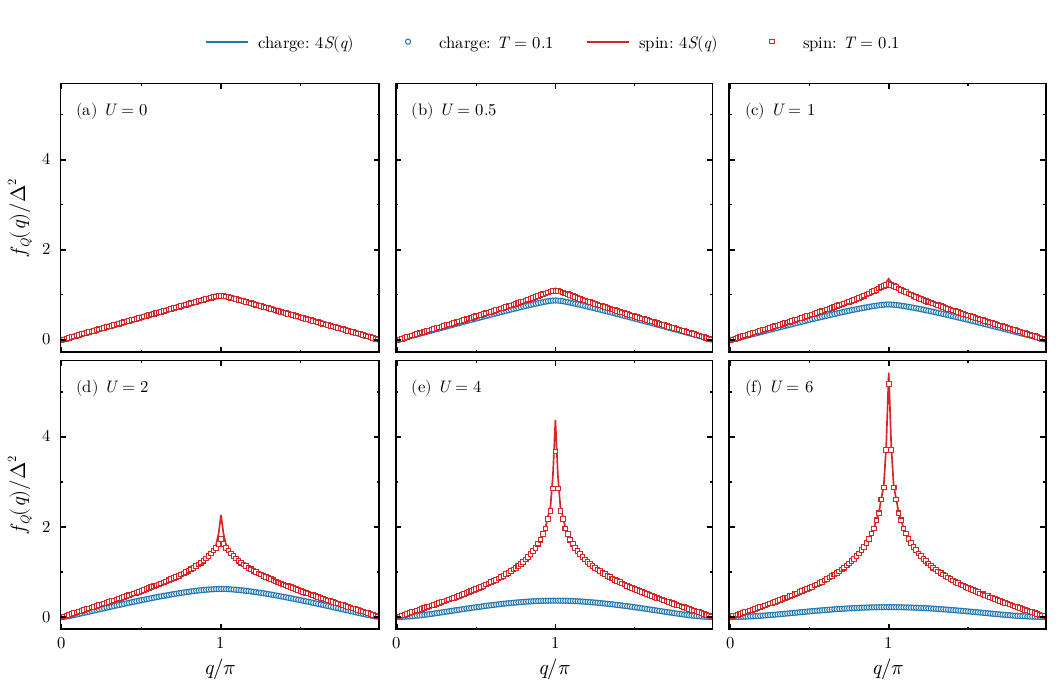}
    \caption{Comparison of the QFI as computed via Eq.~\eqref{eq: DMRG thermal QFI} and the fact for gapped systems at low temperature $f_Q(\mathbf{q}) = 4 S(\mathbf{q})$.}
    \label{fig:qfi vs Sq}
\end{figure}

Now we wish to use the DSF to compute the QFI. 
Given the definitions of $\chi''$ in Eq.~\eqref{eq: chi'' lehmann rep} for an operator and $S(q,\omega)$ in Eq.~\eqref{eq: dsf def}, the fluctuation-dissipation relation follows~\cite{Balut2026} 
\begin{align}
    \chi''(q,\omega,T) &= \frac12\left(1 - e^{-\omega/T}\right) S(q,\omega).
\end{align}
Thus, with $\chi''(q,\omega,T)$ in hand from the DSF, we obtain $f_Q(q)$ as such
\begin{equation}
    \begin{split}
    f_Q(q) &= \frac{4}{\pi}\int_0^\infty d\omega\,\tanh\!\left(\frac{\omega}{2T}\right)\chi''(q,\omega,T)
    \approx \frac{4}{\pi}\,\Delta\omega \sum_{\omega > 0} \tanh\!\left(\frac{\omega}{2T}\right)\chi''(q,\omega,T)\\
    &= \frac{2}{\pi}\,\Delta\omega \sum_{\omega > 0} \tanh\!\left(\frac{\omega}{2T}\right)\left(1 - e^{-\omega/T}\right) S(q,\omega).
    \end{split}
    \label{eq: DMRG thermal QFI}
\end{equation}
Recall the DSF in frequency and momentum was computed with a Gaussian window function, leading to frequency resolution $\delta \omega \sim 1/\sigma$. 
Thus, we set the temperature scale slightly larger than this resolution (in our case of parameters this was $T = 0.1$).
We note that by Eq.~\eqref{eq: dsf def}, the DSF is for the ground state wave function whereas the temperature term $\tanh(\omega/2T)\,(1-e^{-\omega/T})$ appears in the QFI frequency sum rule Eq.~\eqref{eq: DMRG thermal QFI}. 
We refer the reader to Fig.~\ref{fig:qfi vs Sq} which shows the validity of this method. 
The results of the QFI (divided by $\Delta^2$) are shown in Fig.~\ref{fig:qfi compare}. 
We find that only the spin QFI certifies entanglement. Note that since the temperature term is always smaller than one, this dynamical approach to computing the QFI will lead to a systematic underestimate at $T=0$ compared to a static computation of $S(\mathbf{q})$. Nevertheless, because this method generalizes to nonzero temperature and always leads to a more conservative bound, we use it in our analysis.

\begin{figure}[H]
    \centering
    \includegraphics[width=0.5\textwidth]{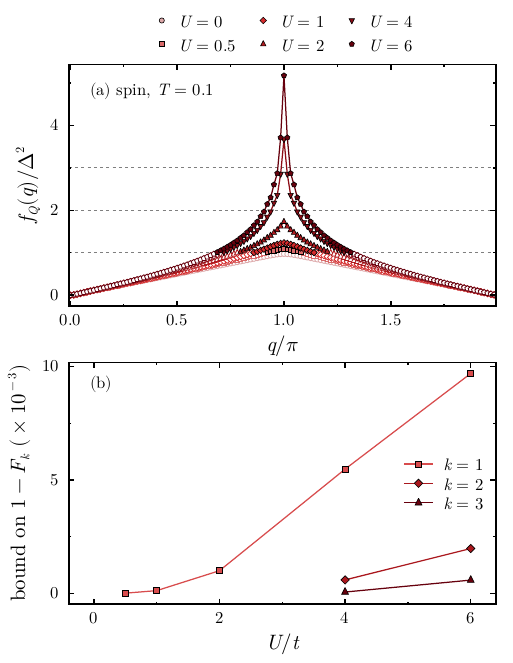}
    \caption{(a) Spin $f_Q(q)/\Delta^2$ at $T = 0.1$ for $U = 0, 0.5, 1, 2, 4, 6$. 
    Filled points ($f_Q(q)/\Delta^2 > 1$) enter the momentum average for the fidelity bound.
    (b) Momentum-averaged lower bound on $1 - F_k$  as a function of $U/t$, averaging over $f_Q(q)/\Delta^2 > k$ for $k = 1, 2, 3$.}
    \label{fig:fidelity bound}
\end{figure}

We also want to check the momentum-averaged QFI bound on the fidelity (Theorem~\ref{theorem: infidelity bound}). 
We take the QFI points with $f_Q(q)/\Delta^2 > k'$, which certify $(k'+1)$-site entanglement, to define our set $\mathcal{K}$. 
We then average the QFI of this set and obtain a lower bound on the infidelity between the ground state and any $k'$-producible state. 
The result is shown in Fig.~\ref{fig:fidelity bound}.

We also know that for a gapped system at low temperature $f_Q(\mathbf{q}) = 4 S(\mathbf{q})$ where $S(\mathbf{q})$ is the static structure factor for the observable of interest. 
As a test of our numerics, we compare this relation in Fig.~\ref{fig:qfi vs Sq} (where the $U=0$ gap is from finite size).

\bibliography{refs.bib}